\documentclass[trackchanges, twocolumn]{aastex701}

\usepackage{graphicx}	
\usepackage{amsmath}	
\usepackage{siunitx} 
\usepackage{comment}
\usepackage{booktabs}

\begin{document}

\title{The rise of the Hubble sequence: bulge-disk growth and galaxy quenching from z=4 to z=0}

\author[orcid=0009-0008-8375-8605,gname='Louis',sname='Quilley']{Louis Quilley}
\affiliation{Jodrell Bank Centre for Astrophysics, Alan Turing Building, University of Manchester, Oxford Road, Manchester M13 9PL, UK}
\email[show]{louis.quilley@manchester.ac.uk}  

\author[orcid=0000-0003-1949-7638,gname=Christopher J., sname='Conselice']{Christopher J. Conselice} 
\affiliation{Jodrell Bank Centre for Astrophysics, Alan Turing Building, University of Manchester, Oxford Road, Manchester M13 9PL, UK}
\email{conselice@manchester.ac.uk}

\author[orcid=0000-0001-6395-4504,gname=Asa F. L., sname='Bluck']{Asa F. L. Bluck} 
\affiliation{Stocker AstroScience Center, Department of Physics, Florida International University, 11200 SW 8th Street, Miami, FL 33199, USA}
\email{abluck@fiu.edu}

\author[0000-0003-0519-9445]{Duncan Austin}
\affiliation{Jodrell Bank Centre for Astrophysics, Alan Turing Building, University of Manchester, Oxford Road, Manchester M13 9PL, UK}
\email{duncan.austin@manchester.ac.uk}  

\author[0000-0002-4130-636X]{Thomas Harvey}
\affiliation{Jodrell Bank Centre for Astrophysics, Alan Turing Building, University of Manchester, Oxford Road, Manchester M13 9PL, UK}
\affiliation{Max-Planck-Institut für Astronomie, Königstuhl 17, D-69117 Heidelberg, Germany}

\email[]{thomas.harvey-3@manchester.ac.uk}

\author[0000-0002-9816-1931]{Jordan C. J. D'Silva}
\affiliation{Jodrell Bank Centre for Astrophysics, Alan Turing Building, University of Manchester, Oxford Road, Manchester M13 9PL, UK}
\email[]{jordan.dsilva@manchester.ac.uk}

\author[0000-0003-0964-7188]{Shuqi Fu}
\affiliation{Department of Astronomy, School of Physics, Peking University, Beijing 100871, People's Republic of China}
\affiliation{Kavli Institute for Astronomy and Astrophysics, Peking University, Beijing 100871, People's Republic of China}
\affiliation{Jodrell Bank Centre for Astrophysics, Alan Turing Building, University of Manchester, Oxford Road, Manchester M13 9PL, UK}
\email{fushuqi@stu.pku.edu.cn}

\author[0009-0006-4327-7618]{Kai Madgwick}
\affiliation{Jodrell Bank Centre for Astrophysics, Alan Turing Building, University of Manchester, Oxford Road, Manchester M13 9PL, UK}
\email[]{kyle.madgwick@postgrad.manchester.ac.uk}

\author[0009-0003-5203-8051]{Megan H. Martinez}
\affiliation{Jodrell Bank Centre for Astrophysics, Alan Turing Building, University of Manchester, Oxford Road, Manchester M13 9PL, UK}
\email[]{megan.martinez@postgrad.manchester.ac.uk}

\author[0009-0001-4012-3043]{Carys J. E. Gilbert}
\affiliation{Jodrell Bank Centre for Astrophysics, Alan Turing Building, University of Manchester, Oxford Road, Manchester M13 9PL, UK}
\email[]{carys.gilbert@postgrad.manchester.ac.uk}

\begin{abstract}

JWST observations have shown that the Hubble sequence is already in place by at least $z\sim4$ and perhaps at even earlier times. To retrace its history, we leverage the JWST COSMOS-Web morphological catalogue to identify and then analyse bulge+disk systems in galaxies at masses $M_\star > 10^9 M_\odot$. We perform SED-fitting of the bulge and disk photometry separately to derive stellar masses, and compute size--mass relations for these components over the redshift range $0 < z < 4$. We find that the disk size--mass relation is consistent with a scenario whereby disks grow through halo gas accretion, whereas the less tight size--mass relations for bulges may be due to several mechanisms (mergers, secular evolution) all contributing together. We model the evolution of the mix of morphologies by looking at the frequency of bulge+disk systems, and the variation in the distribution of bulge-to-total ratios $B/T$ by modelling $P(B/T \mid M_\star, z)$ with Beta distributions. High-mass galaxies are more bulge-dominated, but there is also a transition from more disk-dominated towards more bulge-dominated galaxies with cosmic time, occurring sooner and faster for the more massive systems, indicative of morphological downsizing. Finally, we investigate the consequence of morphological transformations on the star-forming state of galaxies. Using random forest classifiers, we identify bulge mass as the strongest predictor of quenching, therefore relating bulge growth with galaxy quenching.

\end{abstract}


\section{Introduction} \label{sec:intro}

Galaxies exhibit a broad diversity of stellar structures, ranging from disk-dominated systems to compact spheroids and galaxies in which both components contribute substantially to the total stellar mass. This diversity is traditionally described through the Hubble sequence \citep{hubble_1926_ExtragalacticNebulaea}, whose morphological classes are associated with systematic variations in stellar mass, colour or star-formation activity \citep{roberts_1994_PhysicalParametersHubble, kennicutt_1998_StarFormationGalaxiesa, delapparent_2011_EFIGICatalogue4458a}. Recent observational studies, however, increasingly show that these correlations are not necessarily independent: morphology, stellar mass, star-formation activity, and environment are closely coupled \citep{kauffmann_2004_EnvironmentalDependenceRelationsa, conselice_2014_EvolutionGalaxyStructure, guglielmo_2015_StarFormationHistory, perez-millan_2023_RelationMorphologyStar, EC_Gentile_2026_Q1_QuenchingBulgeGrowthEnvironment}, making it difficult to establish which of these properties most fundamentally regulates galaxy evolution \citep{bluck_2019_WhatShapesGalaxy}. Beyond a classification of galaxies according to their appearance, the Hubble sequence's physical relevance must be investigated to understand how the underlying structural components of galaxies emerge and evolve, and how their evolution relates to the growth of stellar mass and the suppression of star formation \citep{quilley_2022_AgingGalaxiesMorphological}.

Our knowledge of galaxy morphology at early cosmic times has been substantially revised by observations with the James Webb Space Telescope (JWST). Its exquisite resolution, and wavelength coverage probing optical rest-frame towards high redshift has revealed a surprisingly large population of Hubble-like morphologies: regular disks, bulges, and disk+bulge systems, at epochs when the Universe was only a few billion years old \citep{ferreira_2022_PanicDisksFirst, ferreira_2023_JWSTHubbleSequence, kartaltepe_2023_CEERSKeyPaper, jacobs_2023_EarlyResultsGLASSJWST}, more so than expected from earlier inferences based on Hubble Space Telescope (HST) imaging. However, visual classification alone remains prone to uncertainty without kinematic information confirming that a galaxy is rotation-dominated \citep{vega-ferrero_2024_NatureDisksHigh}. Such information can be obtained with ALMA \citep{jones_2021_ALPINEALMAIISurvey} or NIRSpec/IFU, which confirmed the disk nature of a $z=3.25$ massive galaxy \citep[the ``Big Wheel'',][]{wang_2025_GiantDiskGalaxy}. Further evidence for the early presence of cold stellar disks comes from the discovery of stellar bars at $z \sim 1-4$ \citep{guo_2023_FirstLook1, leconte_2024_JWSTInvestigationBar, ivanov_2026_DiscoveryBarredspiralGalaxy}.

At a larger population level, \cite{huertas-company_2025_COSMOSWebEmergenceHubble} analysed the abundance of different morphological classes over a broad redshift interval extending to $z\sim7$. Their results show that massive galaxies at $z>4.5$ are still dominated by disturbed morphologies, but that Hubble-type morphologies, including disk- and bulge-dominated systems, emerge rapidly around $z\sim4$ and dominate the morphological diversity of massive galaxies by $z\sim3$. Moreover, \cite{sazonova_2026_HubbleSequenceJWST} found from a UMAP (Uniform Manifold Approximation and Projection) approach on a parameter space of morphological measurements that a continuous sequence of morphologies exists since $z\sim4$.

This rapid emergence raises an important question: what physical structural evolution underlies the appearance of the Hubble sequence? A global morphological classification does not uniquely describe the internal structure of a galaxy. In particular, a disk-dominated galaxy may contain a substantial central bulge, while a galaxy classified as bulge-dominated may retain an extended disk. In that regard, the bulge-to-total ratio, $B/T$, provides a natural parameter that, rather than dividing galaxies into discrete morphological classes, describes the continuous transition from disk-dominated to bulge-dominated systems along the Hubble sequence and directly connects morphology to the relative stellar masses of the two components \citep{simard_2011_CatalogBulge+diskDecompositions,Mendel_2014_CatalogBulgeDisk,quilley_2022_AgingGalaxiesMorphological}. Quantifying these components separately can distinguish between different evolutionary pathways, such as the growth of disks through continued gas accretion and star formation \citep{mo_1998_FormationGalacticDiscs, tacconi_2020_EvolutionStarFormingInterstellar}, the build-up of central components through secular evolution (e.g. bar-driven nuclear growth, see \citealp{leconte_2026_NuclearDiscCosmic}) or through mergers \citep{mendez-abreu_2014_SecularMergerbuiltBulges, martin_2018_RoleMergersDriving, zeng_2026_HowMergersShape}.

So far, most JWST morphological studies have treated galaxies as single systems. This is notably the case of the many investigations based on single-S\'ersic \citep{sersic_1963_InfluenceAtmosphericInstrumental} modelling of the size--mass relation and its evolution at high redshift \citep{ormerod_2024_EPOCHSVISize, allen_2025_GalaxySizeMass, yang_2025_COSMOSWebUnravelingEvolution, miller_2026_EverythingEveryBand, tudorache_2026_PopcosmosGalaxySize}, as galaxy sizes provide one of the most direct quantitative measures of the structural evolution of galaxies. However, a single effective radius and S\'ersic index necessarily combine the structural properties of the bulge and disk, and consequently cannot determine whether the evolution of the global size–mass relation is driven by the growth of disks, the growth or expansion of bulges, or changes in the relative contribution of the two components \citep{quilley_2026_EuclidGalaxyMorphology}. The decomposition of galaxies into bulges and disks in JWST imaging is therefore critical to study these questions, and catalogues with such data are starting to be published \citep{carreira_2026_JWSTAdvancedDeep, yang_2026_COSMOSWebMultiwavelengthMorphological}.

Component-level size–mass relations have been investigated at lower redshift, notably with HST \citep{bruce_2014_DecomposedBulgeDisc, dimauro_2019_StructuralPropertiesClassical, nedkova_2024_Bulge+discDecompositionHFF, cook_2025_DeepExtragalacticVIsible} and demonstrated that bulges and disks follow distinct size–mass relations, highlighting the importance of decomposing galaxies when interpreting their structural evolution. Yet a systematic component-level study of bulge and disk size–mass and size–redshift evolution using JWST rest-frame optical imaging, extending into the epoch in which the Hubble sequence itself emerges, is still lacking.

Therefore, in this work, we investigate the structural and morphological evolution of galaxies from $z=4$ to $z=0$ using data from the wide-area JWST COSMOS-Web survey \citep{casey_2023_COSMOSWebOverviewJWST}. We first measure the size–mass and size–redshift relations of bulge and disk components separately, allowing us to trace their distinct structural growth and determine how the evolution of global galaxy sizes is built from the evolution of their constituent components. This extends previous HST analyses to lower masses by one or two dex at low redshift, which significantly increases the available statistics and traces morphological evolution to earlier times. Then, we investigate the varying mix of morphologies, notably by modelling the conditional distribution $P(B/T\mid M_\star,z)$ to quantify how the relative abundance of disk-dominated, bulge-dominated, and intermediate bulge+disk systems changes as a function of stellar mass and cosmic time. Finally, we use random-forest classification to investigate the relative importance of total stellar mass, bulge mass, disk mass, and $B/T$ in predicting whether galaxies are star-forming or quenched (see \citealp{bluck_2022_QuenchingGalaxiesBulges} for a similar analysis at lower redshifts). By combining component-level structural evolution, the changing morphological mix, and the connection between morphology and quenching, we aim to establish how the Hubble sequence develops from the early Universe into the diverse galaxy population observed today.

In Sect. \ref{sec:data}, we present the COSMOS-Web catalogues used and our selection of bulge+disk systems. In Sect. \ref{sec:methodo}, we describe the SED-fitting performed to derive stellar masses of bulges and disks, as well as the different fitting procedures to compute size--mass relations, size-redshift evolution and morphological mix variation - i.e. $P(B/T\mid M_\star,z)$. In Sect. \ref{sec:results}, we detail the results of this analysis: size--mass relations (Sect. \ref{sec:results-size-mass}), their evolution with redshift (Sect. \ref{sec:results-size-z}), varying mix of morphologies with $M_\star$ and $z$ (Sect. \ref{sec:results-varying-mix-morpho}), and connection between the mass-morphology evolution and galaxy quenching (Sect. \ref{sec:results-quenching}). Finally, in Sect. \ref{sec:discussion}, we discuss the implications of our results on the understanding of the Hubble sequence, its evolution and its relevance to galaxy evolution, while also confronting our analysis against previous similar analysis. Throughout the paper, we use a flat $\Lambda$CDM cosmology with the Planck 2018 parameters: $H_0 = 67.4\,\mathrm{km\,s^{-1}\,Mpc^{-1}}$, $\Omega_{\mathrm{m}} = 0.315$ \citep{planckcollaboration_2020_Planck2018Results}.

\section{Data}\label{sec:data}

\subsection{COSMOS-Web survey and catalogues} \label{sec:data-C25}

Our analysis is based on data from the COSMOS-Web survey, covering 0.54 deg$^2$ in four Near-Infrared Camera (NIRCam) filters (F115W, F150W, F277W and F444W), and 0.2 deg$^2$ in the Mid-Infrared Instrument (MIRI) F770W filter, within the 2 deg$^2$ COSMOS field, already observed by a wide variety of space and ground-based telescopes. More specifically, we use the COSMOS2025 catalogue \citep{shuntov_2025_COSMOS2025COSMOSWebGalaxy}, which is built from COSMOS-Web JWST imaging, along with the available HST, Spitzer, and ground-based data, to provide homogeneous multi-band photometry from the optical to the mid-IR in 37 photometric bands. We mainly use the redshift and stellar mass obtained through SED-fitting of the aforementioned photometry using LePhare \citep{Arnouts1999,Ilbert2006, arnouts_2011_LePHAREPhotometricAnalysis}. 

The structural parameters and information comes from the catalogue of \cite{yang_2026_COSMOSWebMultiwavelengthMorphological}, which performed surface-brightness model-fitting on the COSMOS-Web imaging of the 4 NIRCam bands, treated independently, with GALIGHT. This modelling uses 3 different sets of models: single S\'ersic profile (\citealp{sersic_1963_InfluenceAtmosphericInstrumental}), de Vaucouleurs bulge + exponential disk, and S\'ersic + point-source. The two catalogues are matched using their common COSMOS identifier, avoiding the object losses that can occur with positional cross-matching.

\subsection{Sample selection and completeness} \label{sec:data-sample}

\begin{figure}
    \centering
    \includegraphics[width=\linewidth]{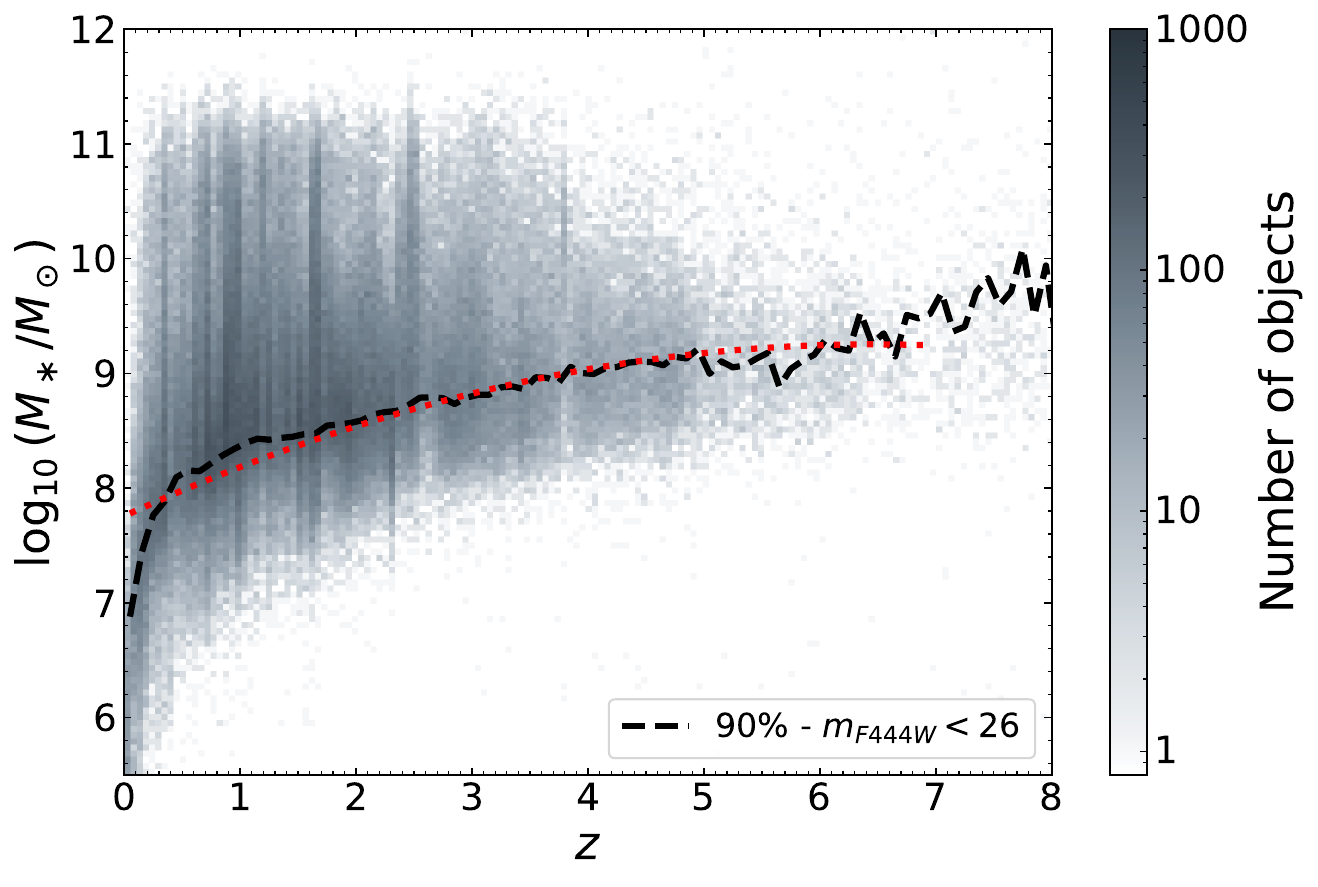}
    \caption{Stellar mass $M_\star$ vs redshift $z$ plane, with both parameters being taken from the COSMOS2025 catalogue. We show as a dashed black line the 90\% mass completeness limit, using the method from \cite{pozzetti_2010_ZCOSMOS10kbrightSpectroscopic}, and as a red line the second degree polynomial fit $M_{\star, \rm lim}(z)$ defining the sample used in this analysis.}
    \label{fig:mass-completeness}
\end{figure}

In terms of our selection for our sample, we start by selecting galaxies brighter than magnitude 26 in the F444W band. We also remove contaminating stars by imposing the criteria: $\chi^2_{best} < \chi^2_{star}$. We then apply the methodology of \cite{pozzetti_2010_ZCOSMOS10kbrightSpectroscopic} to assess the mass completeness of our sample. The resulting $M_\star - z$ is shown in Fig. \ref{fig:mass-completeness}, with the 90\% mass completeness limit $M_{lim}(z)$ as a dashed black line.  We fit this completeness limit using a second-degree polynomial and require all galaxies to be above that limit. We notably obtain a 90\% mass completeness for $M_\star > 10^9 M_\odot$ up to $z=4$. This leads us to a mass-complete sample of galaxies with both $z<4$ and $M_\star > 10^9 M_\odot$. The galaxies with $M_\star < 10^9 M_\odot$ but still above the mass completeness limit at their redshift are kept and shown in the plot, so as to keep the information they provide on low-mass galaxies, but are not included in fits or computations that involve redshift evolution, so as to ensure consistency across redshift throughout our analysis.

The stricter brightness limit of $m_{F444W} < 26$ compared to the more commonly used limit of $m_{F444W} < 27$, as advised in \cite{shuntov_2025_COSMOS2025COSMOSWebGalaxy}, therefore still ensures a satisfying mass completeness, but was chosen to allow for robust morphological analysis. Indeed, we follow here the recommendations of \cite{tang_2025_UnveilingGalaxyStructures} that tested similar GALIGHT model-fitting as the runs of \cite{yang_2026_COSMOSWebMultiwavelengthMorphological} used in this analysis, by injecting mock galaxy images in CEERS images, and found that robust bulge+disk decomposition was possible up to a magnitude of 26 (and 27 for single-S\'ersic). To take into account the difference in depth between CEERS and other surveys, such as COSMOS-Web, \cite{tang_2025_UnveilingGalaxyStructures} translates this limit into a signal-to-noise ratio greater than 10, which is the case for 99.8\% of our mass-complete sample, and even 98.5\% of the faintest objects considered with $25.5 < m_{F444W} < 26$, against 93.5\% and 79.2\% for the next two fainter magnitude bins (of width 0.5).
We also checked the area of our sources to make sure of the validity of our approach, as multi-component models require well-resolved galaxies, and obtained 16th percentile, median and 84th percentile of 131, 199 and 289 pixels for $25.5 < m_{F444W} < 26$, whereas it would have dropped to 45, 82, and 138 pixels respectively for $26.5 < m_{F444W} < 27$. 

\subsection{Identifying bulge and disk systems} \label{sec:data-BD}

To choose which model between the single-S\'ersic, the bulge+disk (de Vaucouleurs+exponential) and the S\'ersic+point-source from \cite{yang_2026_COSMOSWebMultiwavelengthMorphological} was the most well adapted to a galaxy, we compared the Bayesian information criterion (BIC) computed in the F444W band, as a reference, and choose the model with the lowest value. This leads to a sample of 29,689 galaxies identified as bulge+disk systems, among which 20,983 have $M_\star > 10^9 M_\odot$.

\section{Methodology} \label{sec:methodo}

\subsection{SED-fitting of bulges and disks with \texttt{CIGALE}} \label{sec:methodo-SED}

\begin{figure*}[!t]
    \centering
    \includegraphics[width=\linewidth]{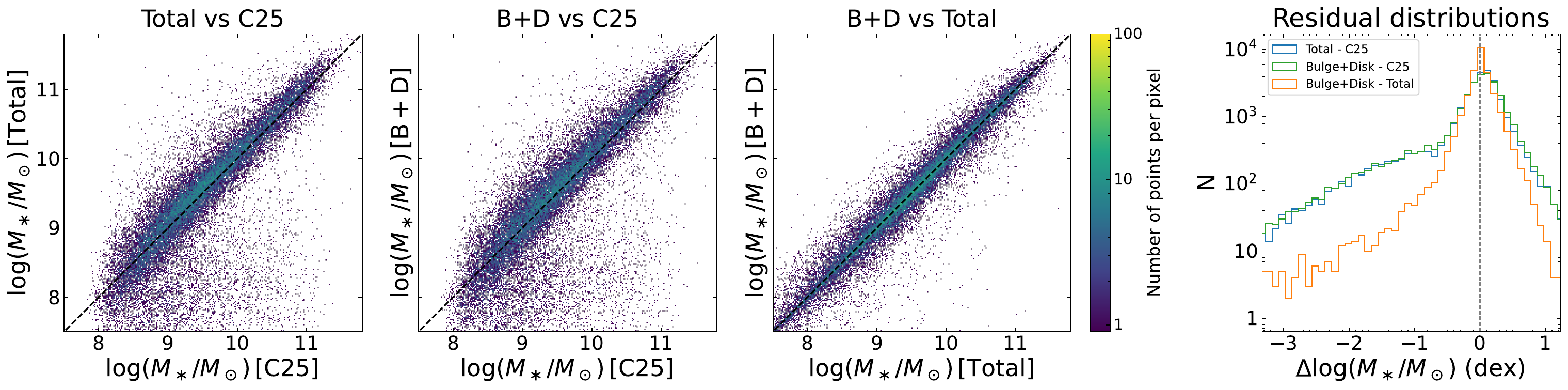}
    \caption{Comparison between the stellar masses available in the COSMOS2025 catalog (C25) and those derived by SED-fitting of the bulge+disk model photometry: `Total' refers to the mass inferred by CIGALE from the total model photometry (summing bulge and disk fluxes), and `B+D' refers to the sum of the bulge and disk masses, each obtained from a CIGALE run on their separate photometry. The three configurations of mass comparisons are shown in the first three panels, whereas the fourth one presents the distribution of the residuals.}
    \label{fig:SED-masses-compare}
\end{figure*}

In order to derive separate masses for the bulge and the disk we use their separate NIRCam 4 band photometry, as well as the LePhare photometric redshifts from COSMOS2025, and run SED-fitting with CIGALE \citep{boquien_2019_CIGALEPythonCode}. Running SED-fitting on such a small number of bands is usually not recommended but here we analyse only stellar mass, typically the most well-constrained parameter. Furthermore, the photometry we have access to corresponds in the rest-frame to near to mid-infrared at low redshifts and optical to near-IR at the higher redshifts considered here. This means we are probing the bulk of the stellar mass in old stars but are more blind to the contribution of newly formed stars (emitting mostly in the UV). This mass contribution is mostly negligible except for very violent starburst galaxies, which we argue should be relatively rare in our sample of regular Hubble sequence galaxies at $M_\star > 10^9 M_\odot$ and $z<4$.

Our CIGALE set-up assumed a delayed star formation history, $\mathrm{SFR}(t) \propto t\,e^{-t/\tau}$, with $\tau = 0.1$--$5$\,Gyr, ages of $0.5$--$7$\,Gyr, and no recent burst, as well as excluding models older than the universe considering the galaxy's redshift. Stellar emission was modelled with the \citet{Bruzual_Charlot_2003_StellarPopSynthesis} simple stellar populations, a \citet{chabrier_2003_GalacticStellarSubstellar} initial mass function and metallicities $Z = 0.008$ and $0.02$. We included nebular emission ($\log U = -2.0$, $n_e = 100\,\mathrm{cm^{-3}}$, $Z_\mathrm{gas} = 0.02$) and applied the modified \citet{calzetti_2000_dust} attenuation law, with $E(B-V)_\mathrm{lines} = 0.1$--$0.6$ and a stellar-to-nebular reduction factor of $0.3$--$1.0$ (no UV bump). An additional $10\%$ error was added in quadrature to the photometric uncertainties.

\begin{figure*}[!t]
    \centering
    \includegraphics[width=\linewidth]{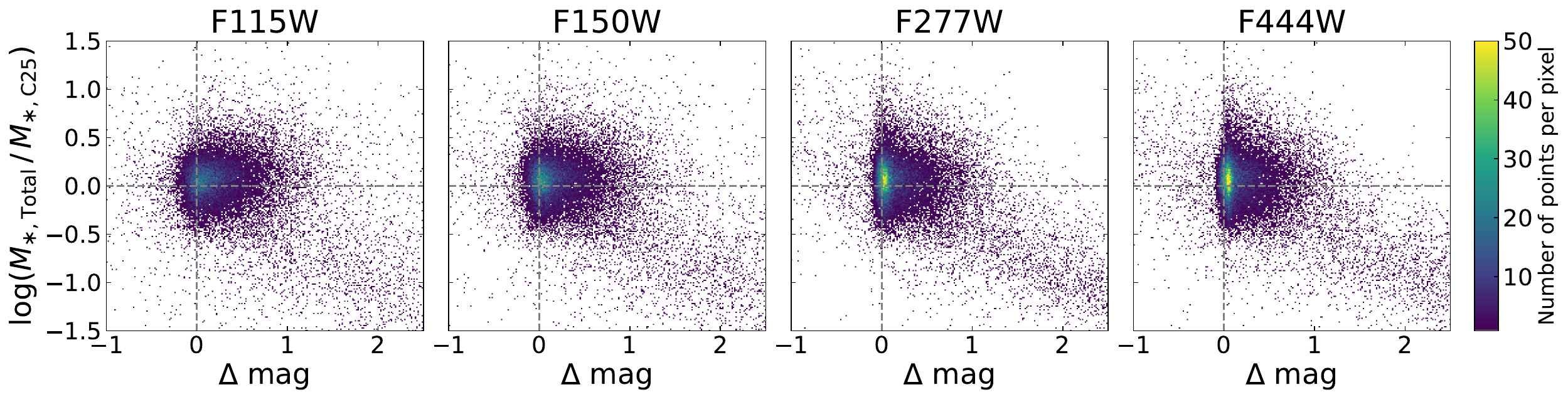}
    \caption{Difference between the `Total' and C25 stellar masses (defined in Fig. \ref{fig:SED-masses-compare} and Sect. \ref{sec:methodo-SED}) versus the difference in the COSMOS-Web photometry between the magnitudes used in the COSMOS2025 catalogue (among many other bands) to perform SED-fitting, and the bulge+disk total model magnitude. The most concerning discrepancies in mass are due to models that fail to recover the total flux, and are therefore unusable fits. We remove them from further analysis (see text).}
    \label{fig:delta-mass-delta-mag}
\end{figure*}

To validate the robustness of our approach, we compare three stellar-mass estimates: (i) "B+D", the sum of the bulge and disk masses, each derived from a separate CIGALE run on the component photometry; (ii) "Total", the mass obtained by running CIGALE with the same set-up on the total (bulge+disk) model photometry; and (iii) "C25", the total stellar mass from COSMOS2025. The latter relies on much more complete photometry and therefore acts as a "ground truth". We show the results of these comparisons in Fig. \ref{fig:SED-masses-compare}. There is a tight agreement between the total masses derived here, whether the SED-fitting is performed on the total photometry or the component. There is also overall agreement with the stellar masses from COSMOS2025, but with a slight systematic offset, such that our analysis obtains slightly more massive galaxies, as well as containing a larger scatter (0.27, 0.29 and 0.13 dex from left to right). 

These differences can be explained by the difference in photometry used, as well as the configuration of the SED-fitting itself (different softwares are used as well as a different set of assumptions). Fig. \ref{fig:SED-masses-compare} also shows a tail of galaxies for which our masses are much lower than those of COSMOS2025, which is more concerning. In Fig. \ref{fig:delta-mass-delta-mag}, we see that these mass offsets are the direct consequence of large magnitude differences between the COSMOS2025 photometry and the total bulge+disk model photometry: the model fails to capture a significant part of the galaxy light. The models with mass offsets higher than 0.5 dex for total vs COSMOS2025 or higher than 0.3 dex for total vs B+D are therefore removed from the rest of the analysis. We also remove galaxies with inferred mass $B/T$ below 0.01 and above 0.99, as these would describe unphysical components. The cleaned sample is constituted of 19274 bulge+disk galaxies (64.9\% of the parent sample), among which 15016 have $M_\star > 10^9 M_\odot$ (71.6\% of the parent sample in this mass range).

\subsection{Fitting size--mass and size-z relations} \label{sec:methodo-fits}

\subsubsection{Size--mass relations}

We investigate the evolution of the size--mass relation of bulges and disks separately over the redshift range $0<z<4$. We use the modelled effective radius $R_e$ of each component as our size measurement. For each redshift interval, we adopt the imaging band closest to rest-frame optical at the redshift range considered. However, at low redshifts, the use of F115W as the bluest band available still probes the near-infrared regime. At higher $z$, this mitigates the variations in $R_e$ arising from the wavelength dependence of galaxy structure.

For each morphological component, we fit the size--mass relation as:
\begin{equation}
    \log_{10}\left(\frac{R_{\rm e}}{\mathrm{kpc}}\right) = \alpha + \beta \log_{10}\left( \frac{M_\star}{M_0} \right),
    \label{eq:size_mass}
\end{equation}
or equivalently,
\begin{equation}
    R_{\rm e} = R_0 \left(\frac{M_\star} {5\times10^{10}\,{\rm M_\odot}} \right)^\beta {\rm kpc}.
    \label{eq:size-mass-lin}
\end{equation}
where $M_\star$ is the stellar mass of the component, $\alpha = \log(R_0)$ and we adopt $M_{0}=5\times10^{10}\,{\rm M_\odot}$, as is done in the literature \citep[see e.g.][]{vanderwel_2014_3DHST+CANDELSEvolutionGalaxy}. We note that $R_0$ represents the effective radius at $M_\star=M_0$, while $\beta$ describes the mass dependence of $R_e$. 


We then fit this relation using the \texttt{linmix} Python package (\citealp{kelly_2007_AspectsMeasurementError}, see also \citealp{allen_2025_GalaxySizeMass} for its use on size--mass relations), a Bayesian linear regression that explicitly accounts for measurement uncertainties in both stellar mass and effective radius and includes an intrinsic dispersion. The underlying relation is modelled as:
\begin{equation}
    y_i =
    \alpha+\beta x_i+\epsilon_i,
    \qquad
    \epsilon_i\sim
    \mathcal{N}(0,\sigma_{\rm int}^2),
    \label{eq:linmix_model}
\end{equation}
where
\begin{equation}
    x_i =
    \log_{10}\left(
    \frac{M_{\star,i}}{M_{0}}
    \right),
    \qquad
    y_i =
    \log_{10}\left(
    \frac{R_{{\rm e},i}}{\mathrm{kpc}}
    \right).
\end{equation}
The observed stellar masses and effective radii are treated as uncertain measurements of their underlying values, with their individual measurement uncertainties propagated directly into the likelihood. The intrinsic dispersion $\sigma_{\rm int}$ accounts for astrophysical scatter around the mean size--mass relation and is inferred simultaneously with $\alpha$ and
$\beta$.

The posterior distributions of $\alpha$, $\beta$, and $\sigma_{\rm int}$ are obtained for each redshift interval. We report the posterior median and the 16th and 84th percentiles as the central value and corresponding uncertainties.

\subsubsection{Redshift evolution of the size--mass relation} \label{sec:methodo-z-evol}

As part of this analysis we are interested in examining how these fitted parameters change with time or redshift.  The redshift evolution of the parameters obtained in the individual redshift bins is subsequently modelled as:
\begin{equation}
    \log_{10}(R_0(z)) = B_{R_0} + A_{R_0}\log_{10}(1+z),
    \label{eq:size-z-evol}
\end{equation}
for the fiducial scale defined in Eq. \ref{eq:size-mass-lin},
\begin{equation}
    \beta(z) = B_\beta+ A_\beta\log_{10}(1+z).
    \label{eq:slope-z-evol}
\end{equation}
for the slope of the relation and
\begin{equation}
    \sigma(z) = B_\sigma+ A_\sigma\log_{10}(1+z).
    \label{eq:scatter-z-evol}
\end{equation}
for its scatter.

The uncertainties on the $R_0$, $\beta$ and $\sigma$ measurements obtained from the posterior distributions in each redshift bin are propagated into the evolutionary fits.

\subsection{Modelling the $B/T$ distribution} \label{sec:methodo-BT-fit-z-mass}

To study the variation in the mix of morphologies, we describe the evolution of the bulge-to-total stellar mass ratio as a function of stellar mass and redshift by modelling the conditional distribution $P(B/T\mid M_\star,z)$ with a Beta distribution. The Beta distribution is well suited to this purpose as it is defined on the interval $[0,1]$ and can reproduce a broad range of distribution shapes:
\begin{equation}
    P(B/T\mid M_\star,z)
    =
    \frac{(B/T)^{\alpha-1}(1-B/T)^{\beta-1}}
    {C(\alpha,\beta)},
    \label{eq:beta-distribution-bt}
\end{equation}
with $C(\alpha,\beta)$ a normalization term, and where $\alpha$ and $\beta$ are allowed to vary with stellar mass and redshift. To reduce parameter covariance, we define centred variables
\begin{equation}
    z' = z-\langle z\rangle,
    \qquad
    m' = \log(M_\star/M_\odot)-\langle\log(M_\star/M_\odot)\rangle.
\end{equation}

\noindent Our fiducial model uses six free parameters and assumes that the logarithms of the two Beta-distribution parameters vary linearly with redshift and stellar mass:
\begin{equation}
    \alpha(z',m') =
    \exp\left(a_0+a_1z'+a_2m'\right),
    \label{eq:alpha-var}
\end{equation}
\begin{equation}
    \beta(z',m') =
    \exp\left(b_0+b_1z'+b_2m'\right).
    \label{eq:beta-var}
\end{equation}
The exponential parametrisation guarantees that $\alpha$ and $\beta$ remain positive. The six parameters are determined by maximising the likelihood of the observed $B/T$ values, or equivalently by minimising the negative log-likelihood
\begin{equation}
    -\ln\mathcal{L}
    =
    -\sum_i \ln P(B/T_i\mid M_{\star,i},z_i).
    \label{eq:likelihood-bt}
\end{equation}

To test whether the dependence on mass and redshift requires an interaction term, we also considered an eight-parameter fit, which is evaluated in Appendix \ref{app:mix-morpho}.

\section{Results} \label{sec:results}

\subsection{Size--mass relations of bulges and disks} \label{sec:results-size-mass}

\begin{figure*}
    \centering
    \includegraphics[width=0.85\textwidth]{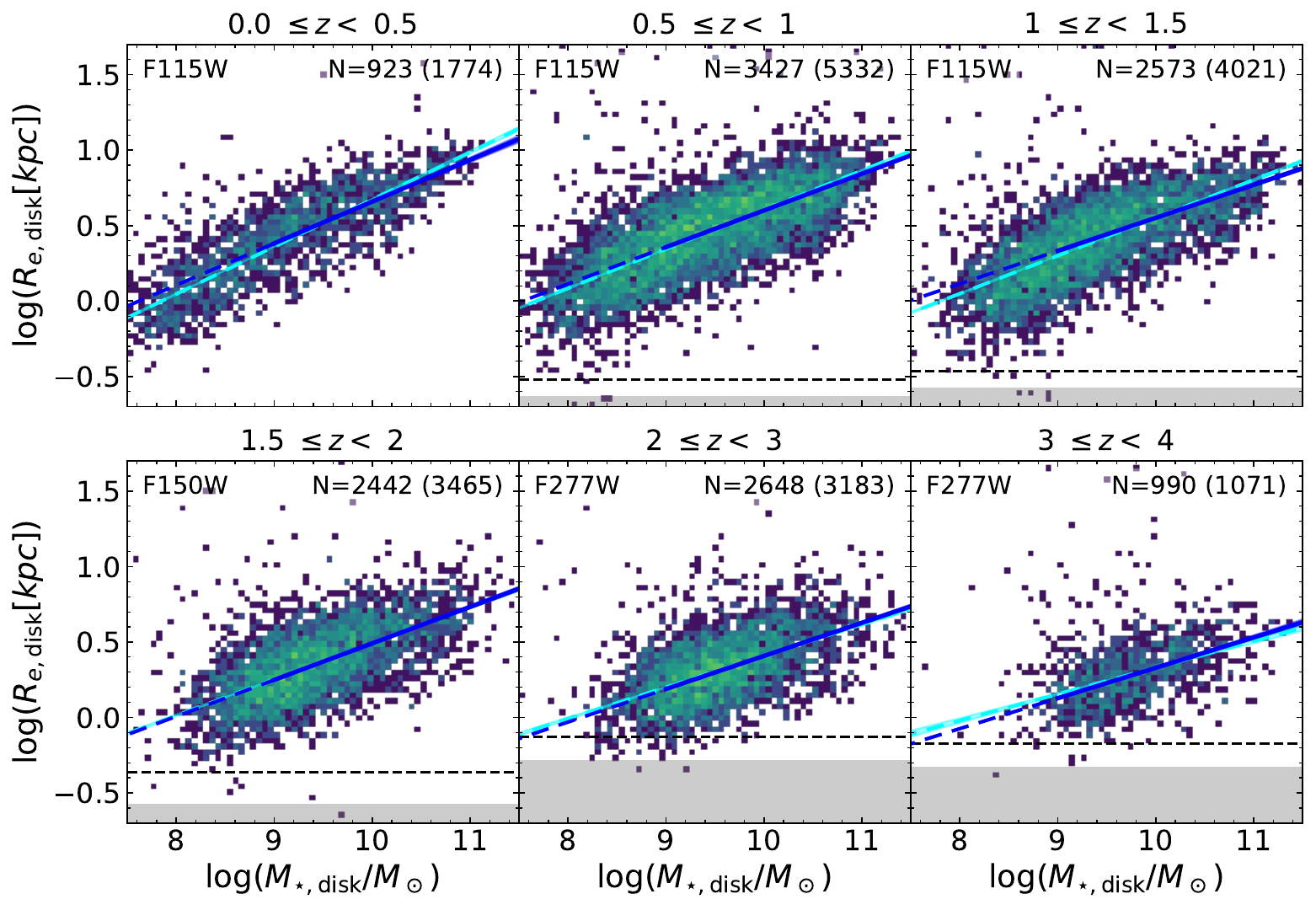}
    \caption{Size--mass relations in bins of redshift for the disk components. The blue and cyan lines represent the relation depending on the chosen mass completeness limit applied: $M_{\star, \rm disk} > 10^9 M_\odot$ (blue, for comparison across redshifts) or $M_{\star} > M_{\star, \rm lim}(z)$ (cyan, using all available points). In the top-right corner are indicated the number of galaxies fitted for these two cases. The dashed horizontal line shows the PSF FWHM in the corresponding band, in physical units at the redshift centre of the bin. The bottom gray area similarly displays sizes below the pixel scale: points in that region are excluded from the fits.}
    \label{fig:disk-size-mass}
\end{figure*}

\begin{figure*}
    \centering
    \includegraphics[width=0.85\textwidth]{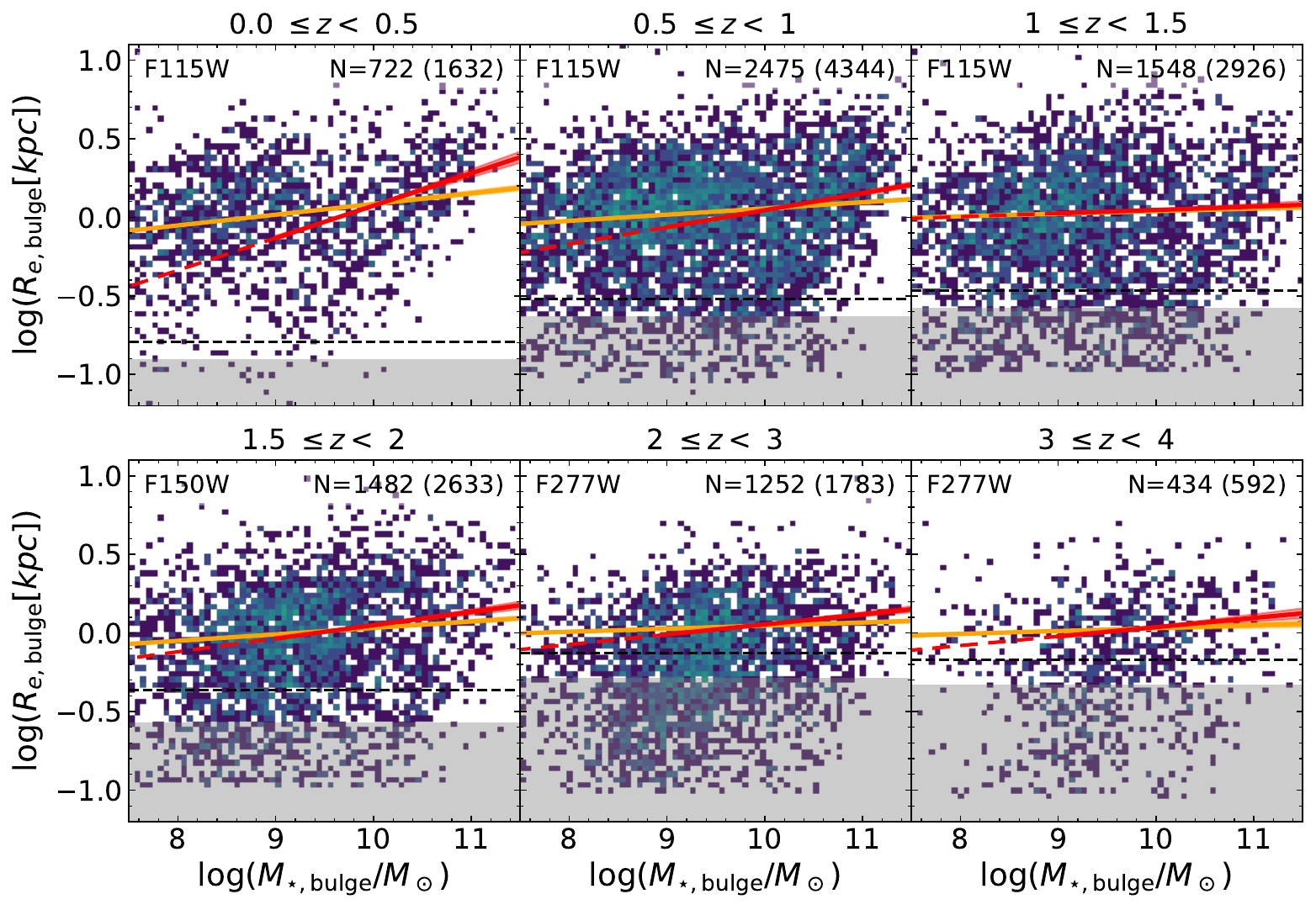}
    \caption{Size--mass relations in bins of redshift for the bulge components. The lines represent the relation depending on the chosen mass completeness limit applied: $M_{\star, \rm bulge} > 10^9 M_\odot$ (red, for comparison across redshifts) or $M_{\star} > M_{\star, \rm lim}(z)$ (orange, using all available points). In the top-right corner are indicated the number of galaxies fitted for these two cases. The dashed horizontal line shows the PSF FWHM in the corresponding band, in physical units at the redshift centre of the bin. The bottom grey area similarly displays sizes below the pixel scale: points in that region are excluded from the fits.}
    \label{fig:bulge-size-mass}
\end{figure*}

We show in Fig. \ref{fig:disk-size-mass} the size--mass relations for the disk components in redshift bins from $z=0$ to $z=4$. Similarly, we show in Fig. \ref{fig:bulge-size-mass} the size--mass relations for the bulge components in redshift bins from $z=0$ to $z=4$. All fitted values and associated uncertainties (from the 16-84th percentiles of the posterior distributions) are listed in Table \ref{tab:size_mass_params}. 

\begin{table*}
    \centering
    \caption{Best-fitting parameters of the size--mass relation, $\log_{10}(R_{\rm e}/{\rm kpc}) = \log(R_0/{\rm kpc}) + \beta \log_{10}(M_\star/5\times10^{10}\,{\rm M_\odot})$, for bulges and disks in each redshift bin. Values are the posterior medians, with superscripts and subscripts giving the upper (84th percentile) and lower (16th percentile) uncertainties, respectively. $\sigma_{\rm int}$ is the modelled intrinsic scatter. The given values are for the sample $M_{\star, \rm comp} > 10^9 M_\odot$ (blue and red lines in Figs. \ref{fig:disk-size-mass} and \ref{fig:bulge-size-mass} respectively).}
    \label{tab:size_mass_params}
    \begin{tabular}{c ccc c ccc}
        \toprule
        & \multicolumn{3}{c}{Bulges} & & \multicolumn{3}{c}{Disks} \\
        \cmidrule(lr){2-4} \cmidrule(lr){6-8}
        Redshift bin & $\beta$ & $\log(R_0)$ & $\sigma_{\rm int}$ & & $\beta$& $\log(R_0)$ & $\sigma_{\rm int}$ \\
        \midrule
        $0 < z < 0.5$ & $0.206^{+0.021}_{-0.021}$ & $0.218^{+0.019}_{-0.020}$ & $0.308^{+0.008}_{-0.008}$ & & $0.277^{+0.014}_{-0.014}$ & $0.852^{+0.012}_{-0.012}$ & $0.161^{+0.004}_{-0.004}$ \\[4pt]
        $0.5 < z < 1$ & $0.108^{+0.011}_{-0.010}$ & $0.121^{+0.010}_{-0.009}$ & $0.310^{+0.004}_{-0.004}$ & & $0.244^{+0.007}_{-0.006}$ & $0.771^{+0.006}_{-0.006}$ & $0.171^{+0.002}_{-0.002}$ \\[4pt]
        $1 < z < 1.5$ & $0.022^{+0.014}_{-0.014}$ & $0.062^{+0.013}_{-0.013}$ & $0.324^{+0.006}_{-0.006}$ & & $0.219^{+0.007}_{-0.007}$ & $0.704^{+0.007}_{-0.007}$ & $0.174^{+0.003}_{-0.002}$ \\[4pt]
        $1.5 < z < 2$ & $0.085^{+0.013}_{-0.014}$ & $0.108^{+0.013}_{-0.014}$ & $0.287^{+0.005}_{-0.005}$ & & $0.242^{+0.008}_{-0.007}$ & $0.660^{+0.008}_{-0.008}$ & $0.178^{+0.003}_{-0.003}$ \\[4pt]
        $2 < z < 3$ & $0.064^{+0.011}_{-0.010}$ & $0.099^{+0.011}_{-0.011}$ & $0.200^{+0.004}_{-0.004}$ & & $0.219^{+0.007}_{-0.008}$ & $0.561^{+0.008}_{-0.008}$ & $0.177^{+0.003}_{-0.002}$ \\[4pt]
        $3 < z < 4$ & $0.059^{+0.018}_{-0.019}$ & $0.078^{+0.018}_{-0.018}$ & $0.208^{+0.007}_{-0.007}$ & & $0.201^{+0.011}_{-0.011}$ & $0.470^{+0.011}_{-0.011}$ & $0.171^{+0.004}_{-0.004}$ \\
        \bottomrule
    \end{tabular}
\end{table*}

\begin{figure*}
    \centering
    \includegraphics[width=0.85\textwidth]{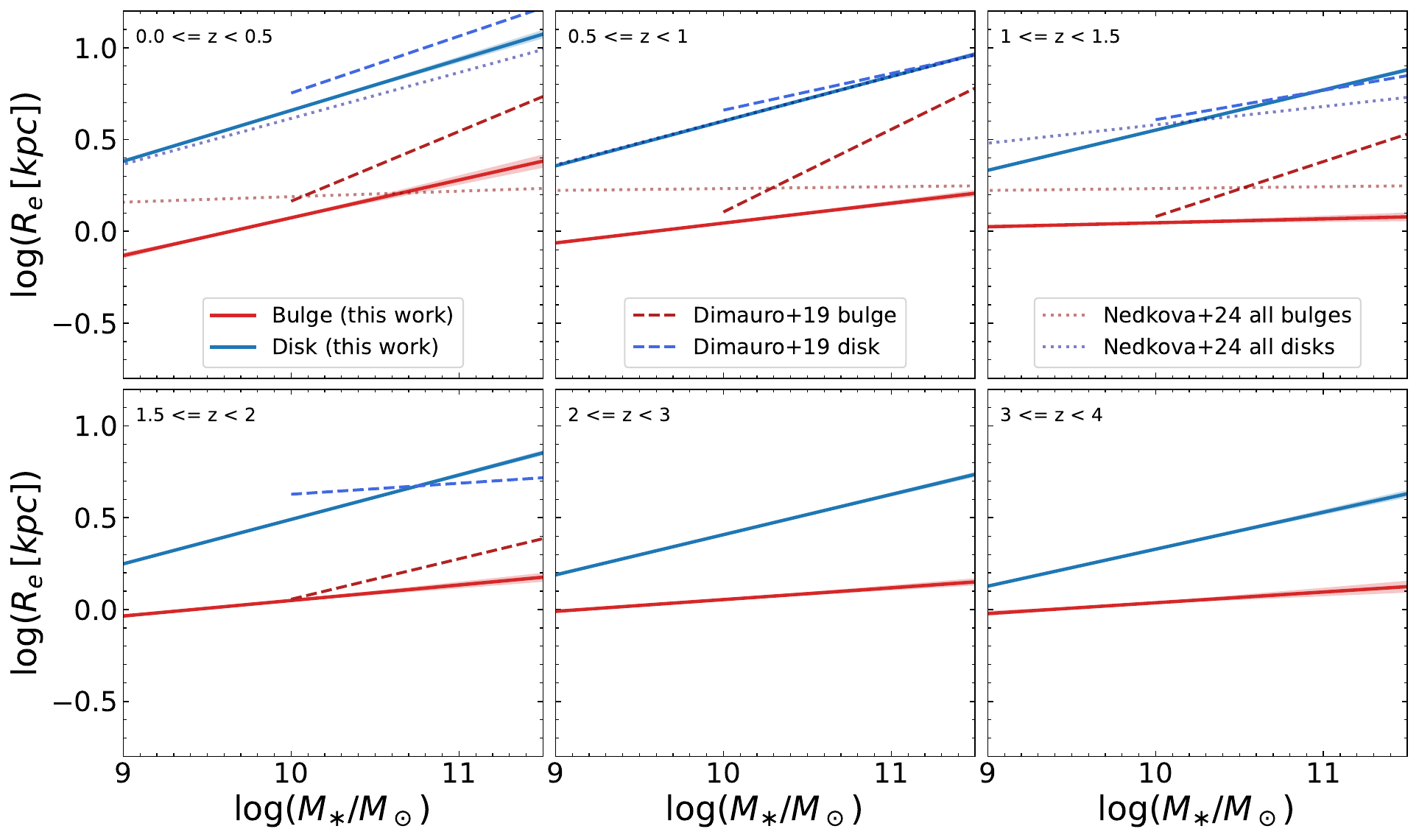}
    \caption{Comparison between the size--mass relations derived in this study with relations from the literature. Red and blue lines represent bulge and disk size--mass relations respectively, whereas the line style (solid, dashed, dotted) differentiate studies according to the legend. We find overall agreement between the various studies, especially for the disks. The different mass completeness limit can have a strong impact on the slope, while preserving similar $R_0$. For bulges, the different choices made in the sample selection lead to more diverse relations.}
    \label{fig:size-mass-literature}
\end{figure*}

Our derived size--mass relations are in overall agreement with previous analyses, as is shown in Fig. \ref{fig:size-mass-literature}, with red and blue lines representing bulge and disk size--mass relations, respectively. The relations derived in the present analysis are shown with solid lines whereas previous studies, all based on HST imaging, and restricted to both lower redshift ranges and higher completeness mass limit, are shown in dashed \citep{dimauro_2019_StructuralPropertiesClassical} or dotted \citep{nedkova_2024_Bulge+discDecompositionHFF} lines. Among the most noticeable differences, we note that in the $1.5<z<2$ range, although the intercept values at the pivot mass are in close agreement, the slopes derived here and in \citet{dimauro_2019_StructuralPropertiesClassical} differ, which we interpret as a consequence of their more limited mass completeness. For the same reason, \citet{dimauro_2019_StructuralPropertiesClassical} find bulge slopes much steeper than the other derived relations. Both \citet{nedkova_2024_Bulge+discDecompositionHFF} and \citet{cook_2025_DeepExtragalacticVIsible} compute two size--mass relations for bulge components, separating them based on their UVJ colors or their compact/diffuse visual aspect, respectively. The wavelength coverage available in COSMOS-Web does not allow us to compute reliable UVJ colors, whereas the visual classification is not compatible with the large statistics, so an in-depth comparison is prevented.

\subsection{Size evolution of bulges and disks} \label{sec:results-size-z}

\begin{figure}
    \includegraphics[width=0.9\linewidth]{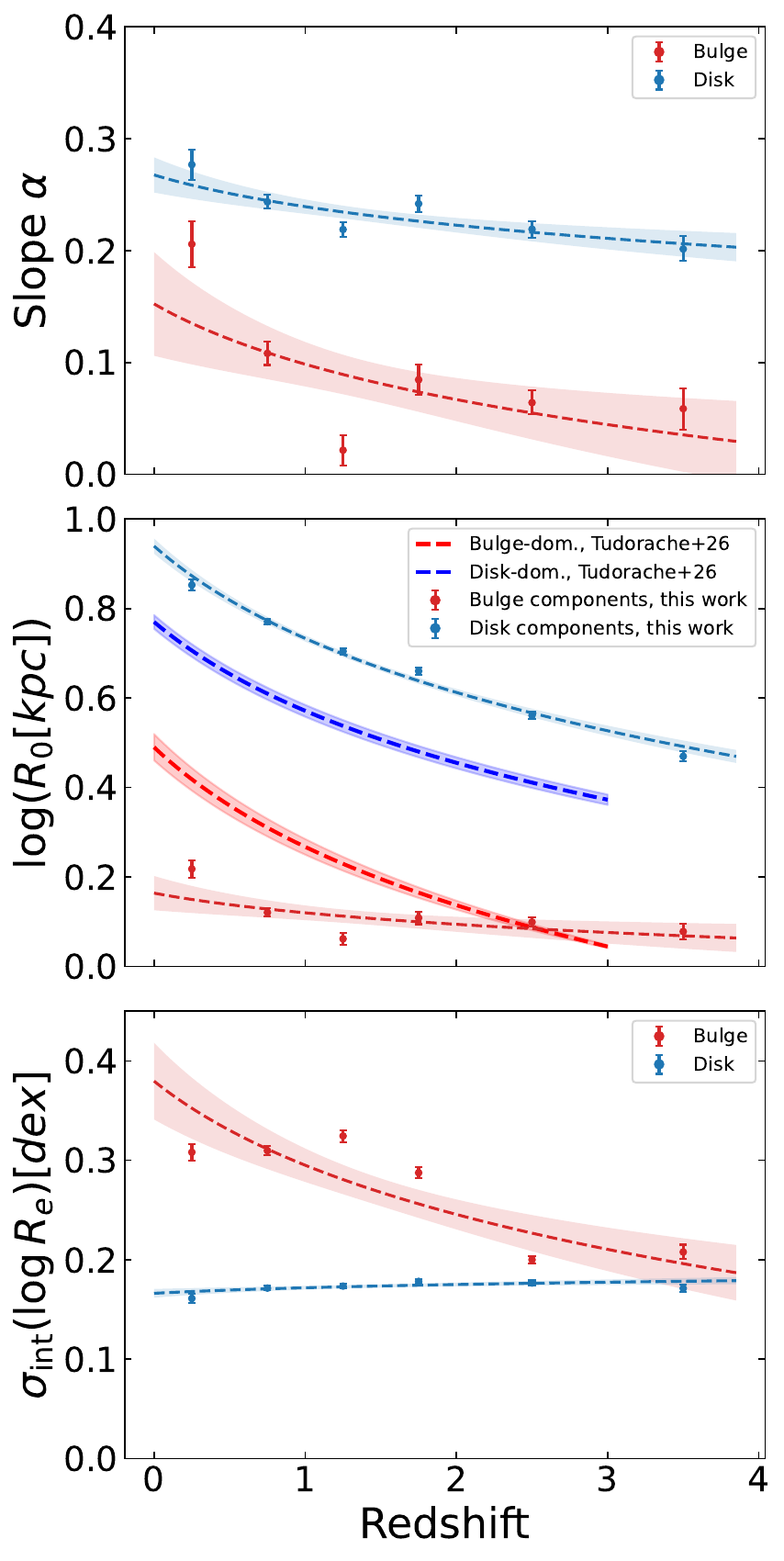}
    \caption{Variations with redshift of the parameters describing the size--mass relations: slope (top), intercept (middle) and intrinsic scatter (bottom). Fitted values are reported in Table \ref{tab:sizemass_evolution}. In the central panel is also shown the redshift evolution of full galaxy sizes for bulge- and disk- dominated galaxies from \cite{tudorache_2026_PopcosmosGalaxySize} for comparison.}
    \label{fig:size-mass-evol}
\end{figure}

We investigate in Fig. \ref{fig:size-mass-evol} the evolution of the size--mass relations for both bulges and disks by fitting the evolution of their three defining parameters: slope, fiducial scale and intrinsic scatter, with redshift, as explained in Sect. \ref{sec:methodo-z-evol}. We emphasize that for the redshift bins [0,0.5] and [2,3] our sizes are measured over red optical to NIR rest-frame wavelength, whereas at other redshifts the effective wavelength traces the optical light. This can slightly affect the redshift evolution measured.
The slope of the disk size--mass relation flattens with increasing redshift, and the typical size of disk decreases with redshift, but the intrinsic scatter of the relation remains roughly constant. The relation for bulges is overall flatter and noisier than the one for disk, but follows the same trend of a slope flattening with increasing redshift, and typical size decreasing with redshift, but these two effects are much weaker. 

\begin{table}
\centering
\caption{Redshift evolution of the size--mass relation parameters for bulges and disks, fitted as $y = B + A\,\log_{10}(1+z)$ (see Sect. \ref{sec:methodo-z-evol}).}
\label{tab:sizemass_evolution}
\begin{tabular}{llcc}
\hline\hline
Component & Parameter & $B$ & $A$ \\
\hline
Bulge & Slope     & $0.152 \pm 0.046$ & $-0.179 \pm 0.109$ \\
      & Intercept & $0.164 \pm 0.038$ & $-0.146 \pm 0.092$ \\
      & Scatter   & $0.380 \pm 0.039$ & $-0.281 \pm 0.088$ \\
\hline
Disk  & Slope     & $0.268 \pm 0.016$ & $-0.094 \pm 0.038$ \\
      & Intercept & $0.940 \pm 0.017$ & $-0.686 \pm 0.042$ \\
      & Scatter   & $0.166 \pm 0.004$ & $0.019 \pm 0.011$ \\
\hline
\end{tabular}
\end{table}

We also compare in Fig. \ref{fig:size-mass-evol} central panel the size-$z$ evolution derived in our analysis to the study of \citet{tudorache_2026_PopcosmosGalaxySize}, which looked at size--mass relations for bulge-dominated and disk-dominated galaxies respectively, also using the COSMOS2025 catalogue, but using $R_e$ of the full galaxy derived in \citet{shuntov_2025_COSMOS2025COSMOSWebGalaxy} across the four NIRCam band imaging. Component sizes differ from galaxy sizes, even if they are dominant, as long as they do not represent the quasi-totality of the flux (see \citealp{quilley_2026_EuclidGalaxyMorphology} for a breakdown of component versus galaxy sizes, as well as other fitted parameters), and the different wavelengths used for measuring sizes are two factors preventing a straightforward comparison. We interpret the disk size offset as the result of the bulge light, whose central concentration leads to a single-S\'ersic profile fit that underestimates the disk size. Still, we notice that this offset remains constant and a similar evolution with redshift is obtained. For bulges, the typical sizes are in the same range between both studies at high redshifts, but there is a stronger growth towards lower redshifts for bulge-dominated galaxies than bulge components.

Finally, it is also worth mentioning that \cite{genin_2025_DAWNJWSTArchive} and \cite{carreira_2026_JWSTAdvancedDeep} derived size-redshift evolution for bulges and disks separately (over $0<z<6$ and $1<z<10$ respectively), but looking at either the mean $R_e$ or fitting all galaxies in the $R_e - z$ plane altogether, which prevents a meaningful direct comparison. Still, both studies found a mild increase of the bulge size with cosmic time and a much stronger one for disks, with $A_{R_0}$ (from Eq.\ref{eq:size-z-evol}) of $-0.234 \pm 0.03$ and $-1.091 \pm 0.043$ for bulges and disks, respectively, in \cite{carreira_2026_JWSTAdvancedDeep}.

\subsection{Varying mix of morphologies with redshift and stellar mass} \label{sec:results-varying-mix-morpho}

\begin{figure*}[p]
    \centering
    \includegraphics[width=0.7\textwidth]{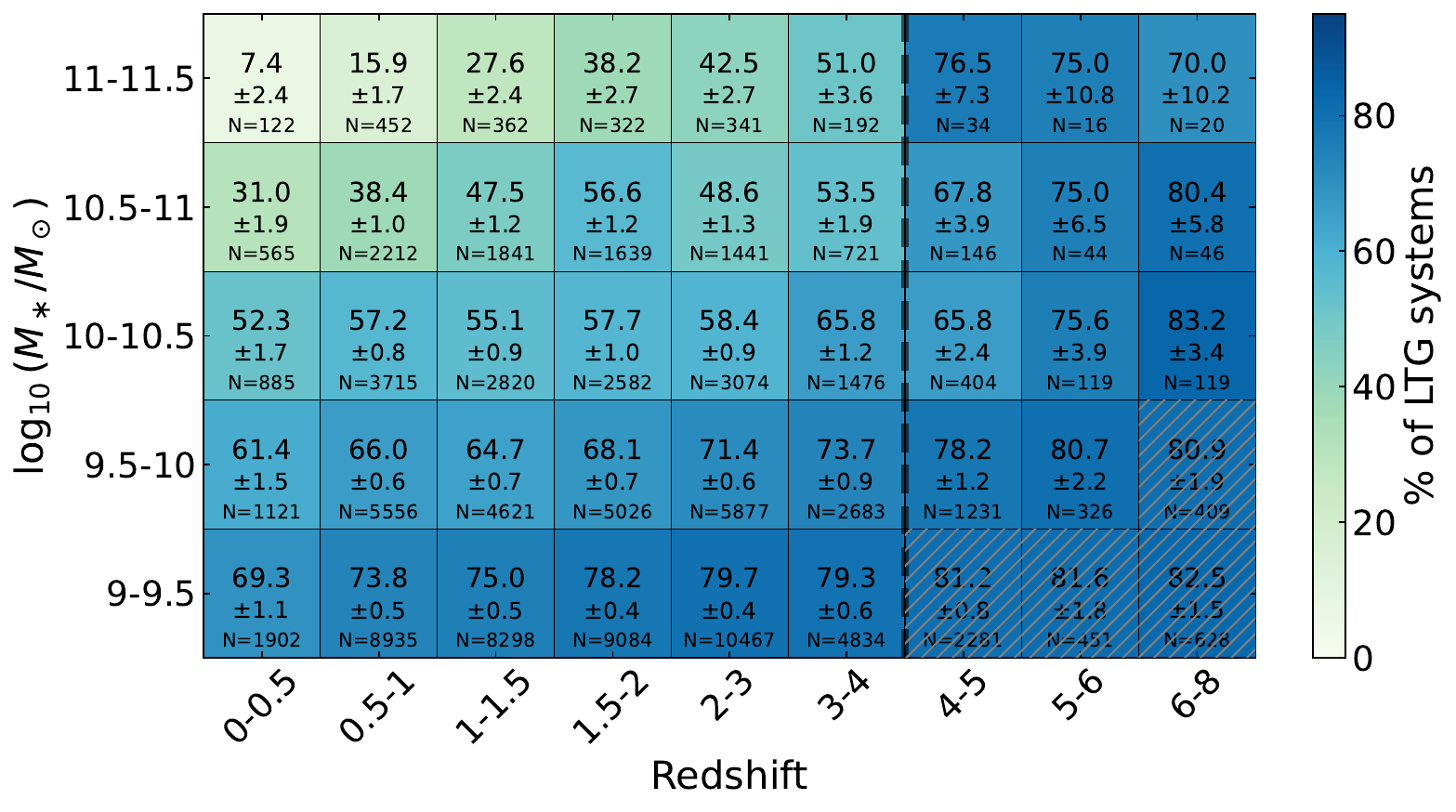}
    \includegraphics[width=0.7\textwidth]{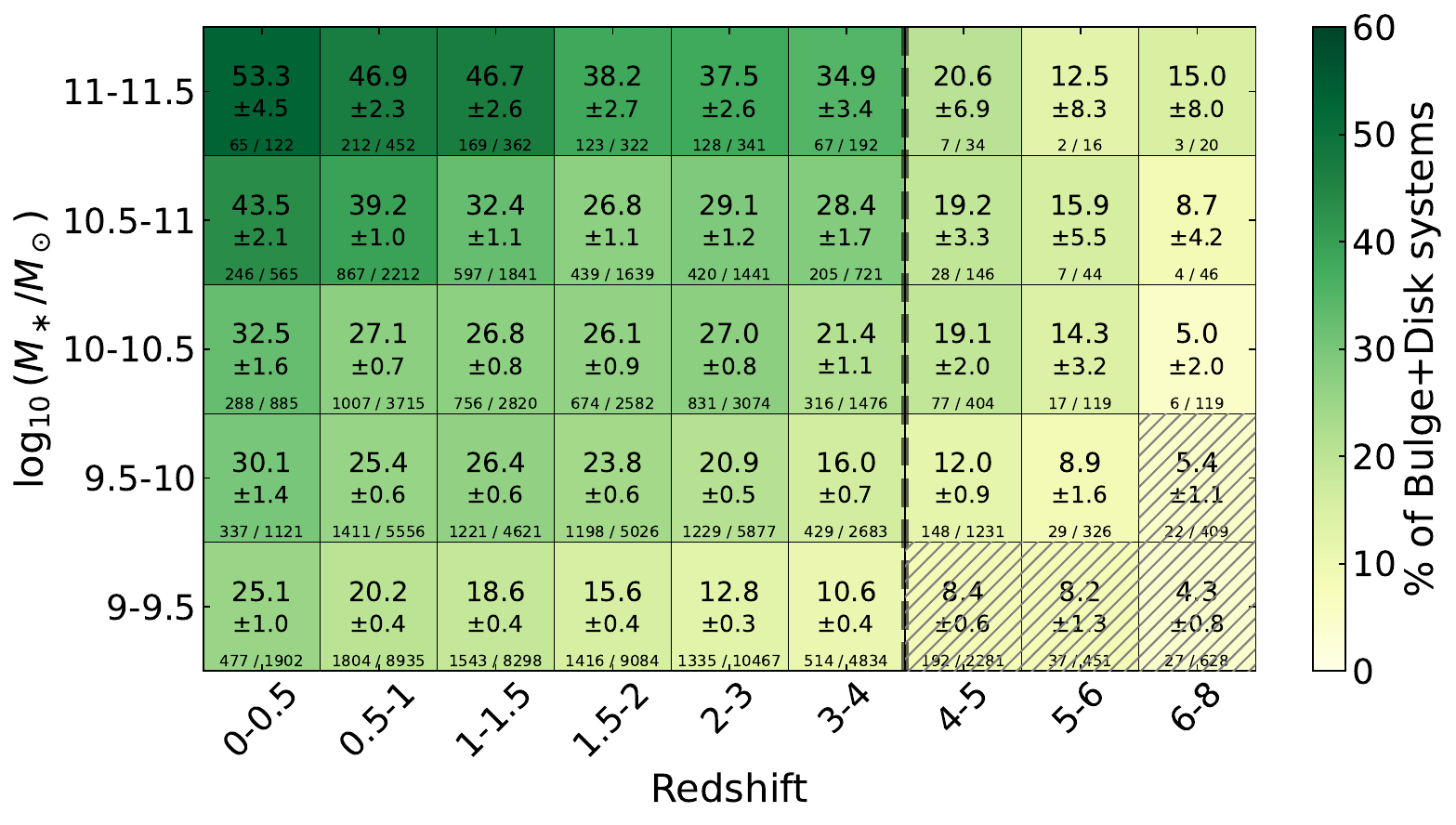}
    \includegraphics[width=0.7\textwidth]{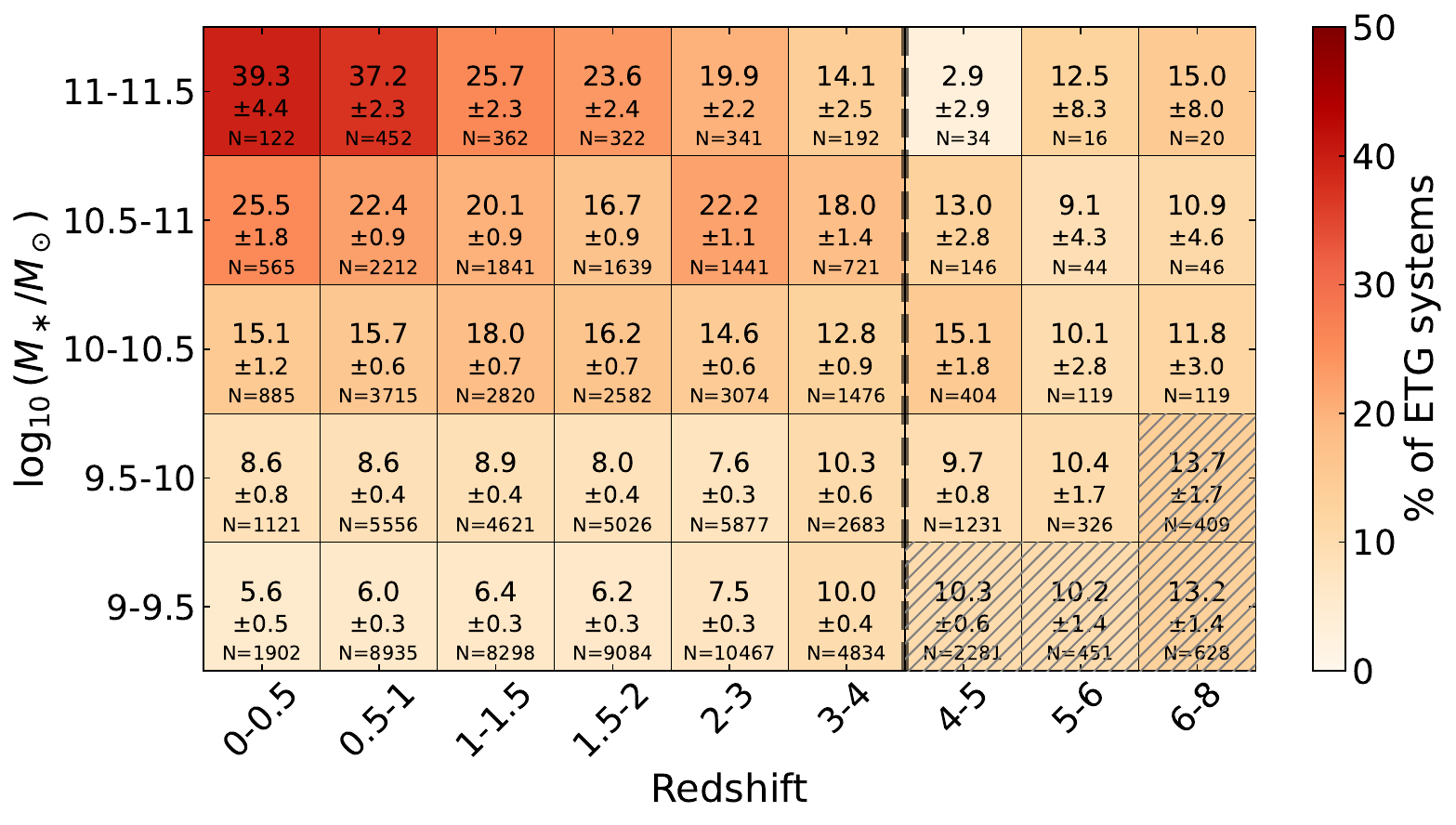}
    \caption{Distribution of the mix of galaxy morphologies, represented by the percentage of galaxies classified in each of the three morphological classes (disk, bulge+disk, spheroid from top to bottom) as a function of stellar mass and redshift. The cells with grey hashes are those affected by mass incompleteness whereas $z>4$ must be interpreted with caution due to the dominance of peculiar galaxies (see text). Disks dominate at low masses and high redshifts, but their fraction decreases with both mass and time (inverse redshift), therefore describing the progressive settlement of the diversity of morphological types forming the Hubble sequence.}
    \label{fig:fraction_morphologies}
\end{figure*}

Using the BIC of the three modelling methods, we can separate galaxies best modelled by a bulge+disk from others. For the galaxies whose profile is better adjusted by a single S\'ersic profile or a S\'ersic profile + central point-source, we use the S\'ersic index to further separate them into disk - or late-type - ($n \leq 2.5$) and spheroidal - or early-type - galaxies ($n > 2.5$).

\begin{figure*}[!t]
    \centering
    \includegraphics[width=0.95\textwidth]{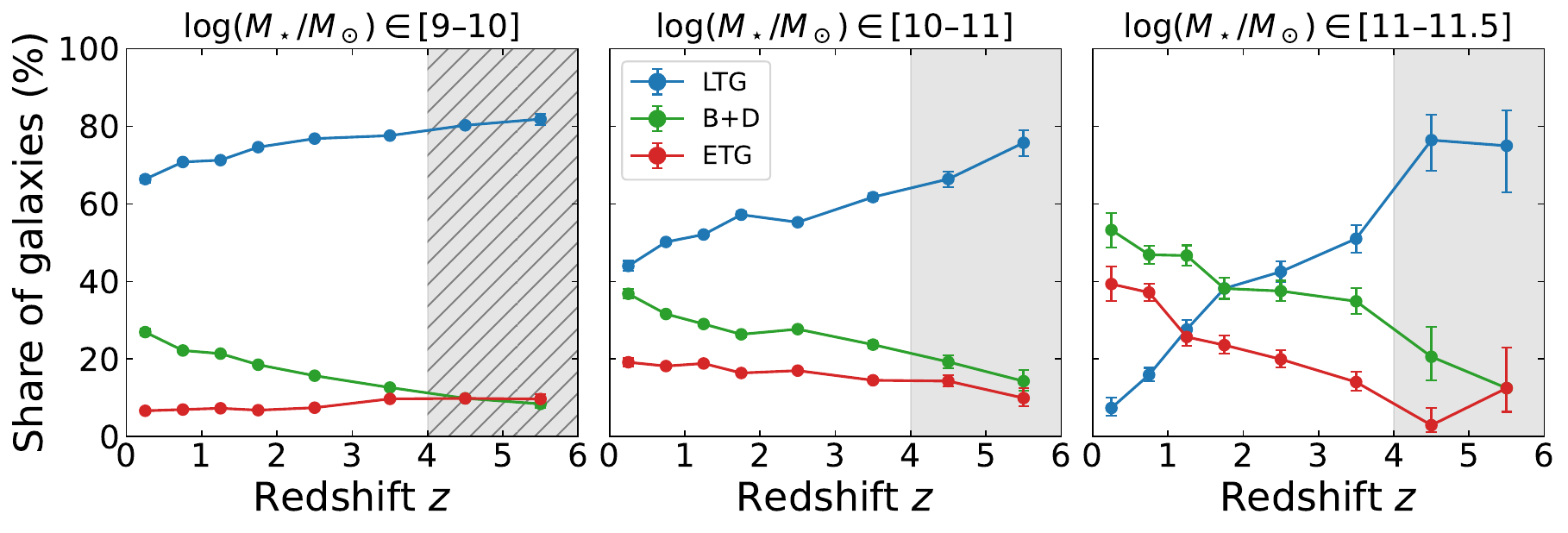}
    \caption{Redshift evolution for the three morphological classes: Late-type galaxies (LTG, blue), Bulge+Disk (B+D) combined systems (green) and early type galaxies (ETG, red) in bins of stellar mass. Displayed uncertainties on the fractions are Wilson score intervals. The shaded grey regions at $z>4$ correspond to redshifts where our results are impacted by the lack of a distinct peculiar morphology class (see text), although some peculiars will be within the LTG class. At low masses, it is also impacted by incompleteness (hatched region). LTG dominate at low masses and are still the main galaxy class at intermediate masses. The fraction of LTG decreases with time, slightly at low masses where B+D galaxies become more prevalent, and dramatically at high masses, where both ETG and B+D galaxies see their proportion rise significantly.}
    \label{fig:class_fraction_morphologies_vs_redshift}
\end{figure*}

Figure \ref{fig:fraction_morphologies} shows the relative percentage of each of the three classes: disk/LTG, bulge+disk and spheroid/ETG, as a function of mass and redshift, and Fig. \ref{fig:class_fraction_morphologies_vs_redshift} shows the same information in a more compact way, plotting the redshift evolution in bins of mass. The vertical line at $z=4$ delimits the moment from which the Hubble sequence has been observed to be in place \citep{huertas-company_2025_COSMOSWebEmergenceHubble, sazonova_2026_HubbleSequenceJWST}, so at higher redshifts, caution must be exercised, as many systems are surely peculiar (or clumpy, merging, irregular, etc) therefore inadequately modelled by any elliptically symmetric and regular profile. In the Local Universe, irregulars are well modelled by a single-S\'ersic model with $n\sim1$, similarly to late-type disks \citep{quilley_2022_AgingGalaxiesMorphological}, which could contribute to the high incidence of LTG at high-z. The hashed regions in both figures \ref{fig:fraction_morphologies} and \ref{fig:class_fraction_morphologies_vs_redshift} are those affected by mass incompleteness. The percentage of disk systems decreases with both mass and cosmic time whereas both bulge+disk and spheroidal sources follow the inverse trend. The decrease of the LTG fraction with cosmic time is steeper at higher masses. This decline is accompanied by an increasing prevalence of B+D systems at low masses, while at high masses, both B+D and ETG populations become increasingly dominant over time.

\begin{figure*}[!t]
    \centering
    \includegraphics[width=0.95\linewidth]{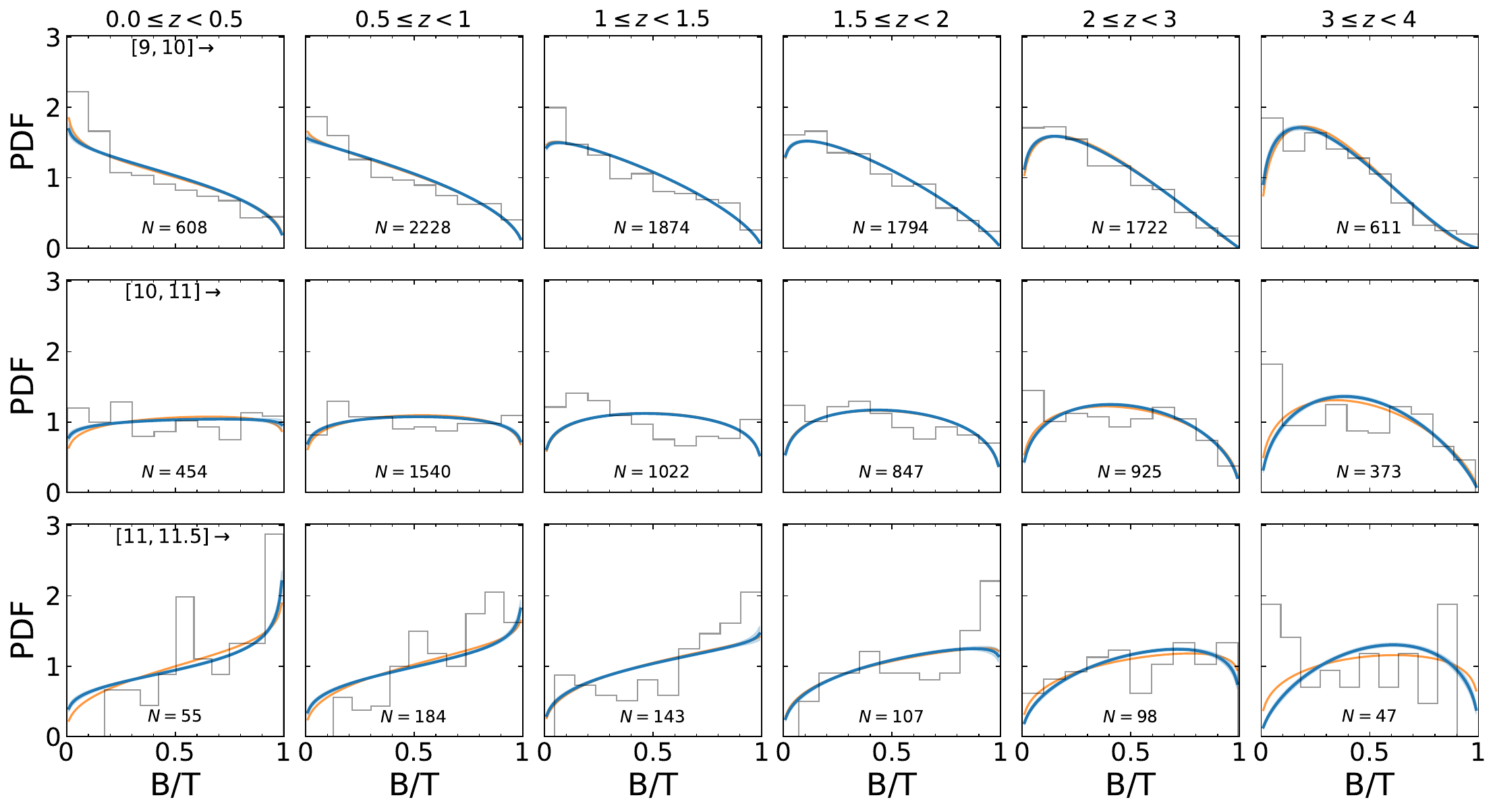}
    \caption{Histograms of the bulge-to-total ratio $B/T$ in bins of both stellar mass (rows) and redshift (columns). The blue line shows the Beta probability distribution function $P(B/T\mid M_\star,z)$ best-fit solution to the full sample of bulge+disk galaxies with $M_\star > 10^9 M_\odot$ and $z<4$. The blue shaded area around the line represents the 16-84 percentiles distribution obtained by bootstrapping. The orange line represents the best-fit solution for a more complex model with an interaction term, discussed in Appendix \ref{app:mix-morpho}.}
    \label{fig:BT_histograms}
\end{figure*}

Within the bulge+disk systems, there remains a large diversity of objects with the various classes of spirals with increasingly prominent bulges from Sc to Sa, the lenticulars with both important bulge and disk, as well as bulge-dominated systems with a residual disk component. This diversity is transcribed by the distribution of $B/T$. We therefore model the variation of B/T with mass and redshift by fitting a Beta probability distribution function to all the bulge+disk galaxies (see Sect. \ref{sec:methodo-BT-fit-z-mass}). The distributions of $B/T$ in bins of mass and redshift are plotted in Fig. \ref{fig:BT_histograms} with the best-fit model appearing as a blue solid line, and 68\% confidence interval as a blue area around (mostly too narrow to be seen). The distributions of the fitted parameters were estimated from 1000 bootstrap realisations, with the median and 16th–84th percentiles used to quantify the central value and 68\% confidence interval. We obtain for the constant, redshift and mass terms of the $\alpha$ and $\beta$ defining the varying Beta distribution from Eqs. \ref{eq:beta-distribution-bt}, \ref{eq:alpha-var} and \ref{eq:beta-var}:
\begin{equation}
\begin{aligned}
a_0 = 0.122^{+0.009}_{-0.009}, \
a_1 = 0.101^{+0.012}_{-0.012}, \
a_2 = 0.130^{+0.018}_{-0.016}, \\
b_0 = 0.429^{+0.012}_{-0.011}, \
b_1 = 0.170^{+0.014}_{-0.015}, \
b_2 = -0.311^{+0.017}_{-0.018}.
\end{aligned}
\end{equation}

\begin{figure*}
    \centering
    \includegraphics[width=0.7\linewidth]{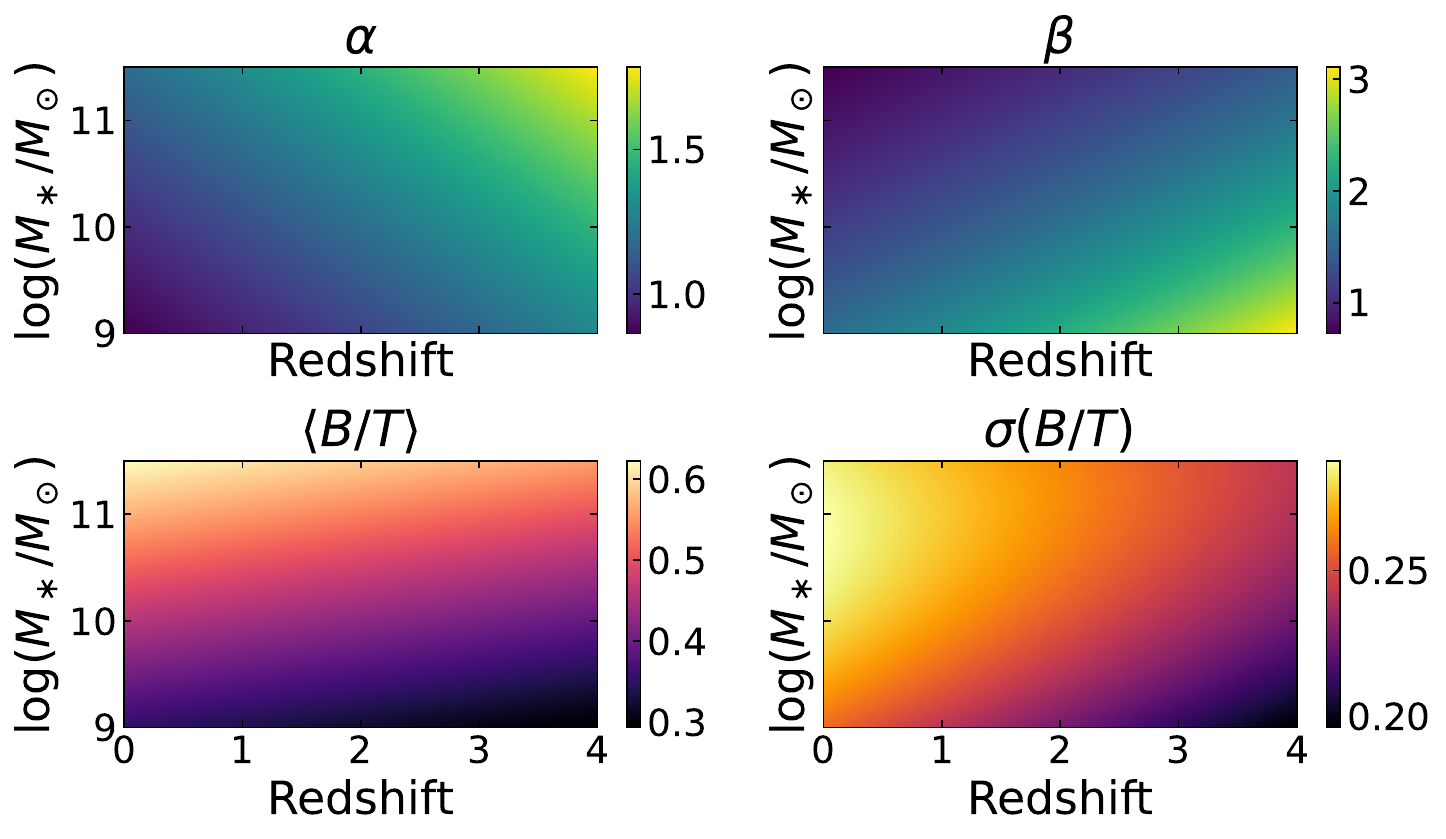}
    \caption{Variation in the $M_\star - z$ plane (restricted to fitted values) of the $\alpha$ and $\beta$ parameters (top row) describing the Beta distribution of $B/T$ at the given $(M_\star, z)$ coordinate, as well as the mean value and standard deviation (bottom row) of this fitted $B/T$ distribution. In all panels, there is significant variation along both axes indicating that galaxies of different masses have different morphologies, with more bulge-dominated systems at higher masses, but also that this mix of morphologies evolves with cosmic time, from more disk-dominated towards more bulge-dominated systems.}\label{fig:aplha_beta_grid}
\end{figure*}

We display in Fig. \ref{fig:aplha_beta_grid} the inferred behaviour of $\alpha(z, M_\star)$ and $\beta(z, M_\star)$ as well as the resulting mean and standard deviation of the corresponding Beta distribution. This model reveals a clear dependence of the B/T distribution on both stellar mass and redshift. The positive coefficient $a_2$, combined with the negative coefficient $b_2$, indicates that increasing stellar mass shifts the Beta distribution towards larger B/T, demonstrating a progressive increase in bulge dominance with stellar mass. In contrast, although both $a_1$ and $b_1$ are positive, the stronger redshift dependence of $\beta$ causes the distribution to shift towards lower B/T at fixed stellar mass towards higher redshift. Thus, the model describes a population in which bulge-dominated systems become increasingly prevalent towards high stellar masses, while, at a given mass, galaxies tend to be more disk-dominated at earlier cosmic times. This provides a quantitative description of the emergence of the Hubble sequence, with the mass dependence indicating the progressive build-up of central stellar components and the redshift dependence indicating the increasing importance of disks at earlier epochs.

\begin{figure*}
    \centering
    \includegraphics[width=0.95\linewidth]{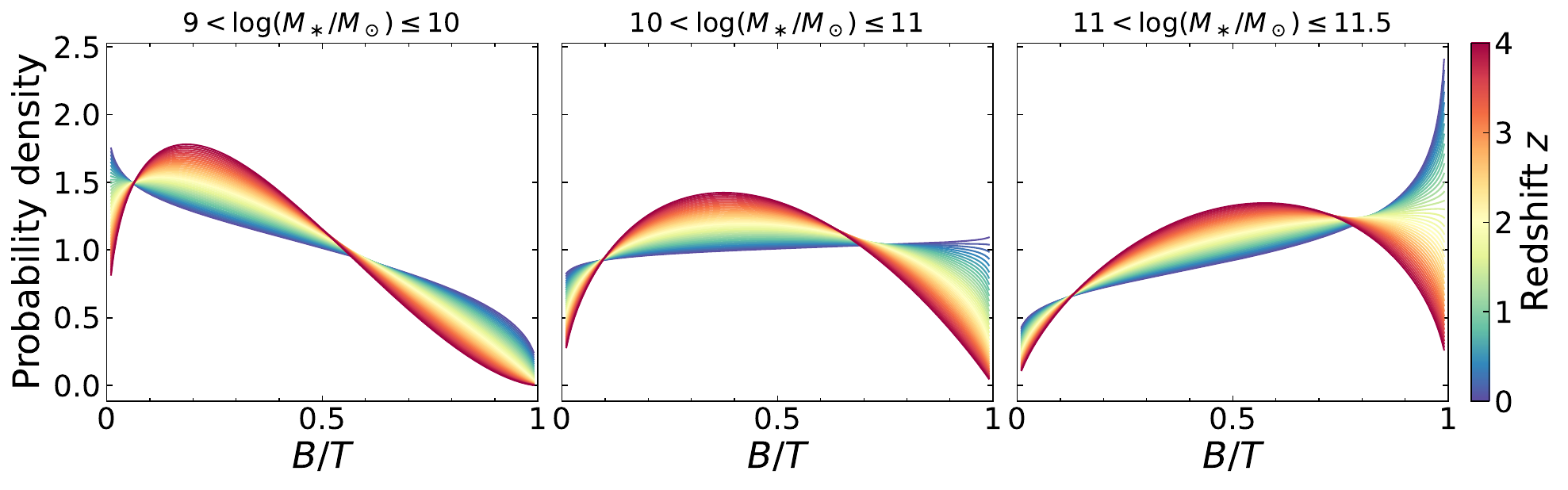}
    \caption{Redshift evolution of the best-fit conditional distribution $P(B/T \mid M_\star, z)$ from the six-parameter model (Eqs.~\ref{eq:beta-distribution-bt}--\ref{eq:likelihood-bt}; blue lines in Fig.~\ref{fig:BT_histograms}). Each panel shows a mass bin, evaluated at its central mass ($\log M_\star/M_\odot = 9.5$, $10.5$, and $11.25$). Curves are drawn at regular redshift intervals between $z=0$ (blue) and $z=4$ (red), as indicated by the colour bar. At fixed mass, the distribution shifts towards lower $B/T$ with increasing redshift, while at fixed redshift it shifts towards higher $B/T$ with increasing stellar mass.}
    \label{fig:BT_distrib_bin_mass_z_cmap}
\end{figure*}

\subsection{Influence of mass and morphology on the quenching of galaxies} \label{sec:results-quenching}

Using COSMOS-Web data, \cite{shuntov_2025_COSMOS2025COSMOSWebGalaxy} and \cite{yang_2026_COSMOSWebMultiwavelengthMorphological} demonstrated that structural parameters such as B/T (in light) correlate strongly with the star-forming state (star-forming or quiescent) of a galaxy, using either the NUV-r-J plane or the $SFR-M_\star$ main sequence, highlighting the close connection between component structure and star-formation activity.

We further investigate this connection by looking at the dependence of the star-forming state of a galaxy on its total stellar mass $M_\star$, its overall morphology - parametrized by $B/T$ (in mass), and its component masses $M_{\star, \rm bulge}$ and $M_{\star, \rm disk}$ (similarly to \citealp{lang_2014_BulgeGrowthQuenching, bluck_2014_BulgeMassKing,  bluck_2022_QuenchingGalaxiesBulges}).

\subsubsection{The mass-morphology parameter space} \label{sec:results-quenching-plane}

\begin{figure*}
    \centering
    \includegraphics[width=0.8\linewidth]{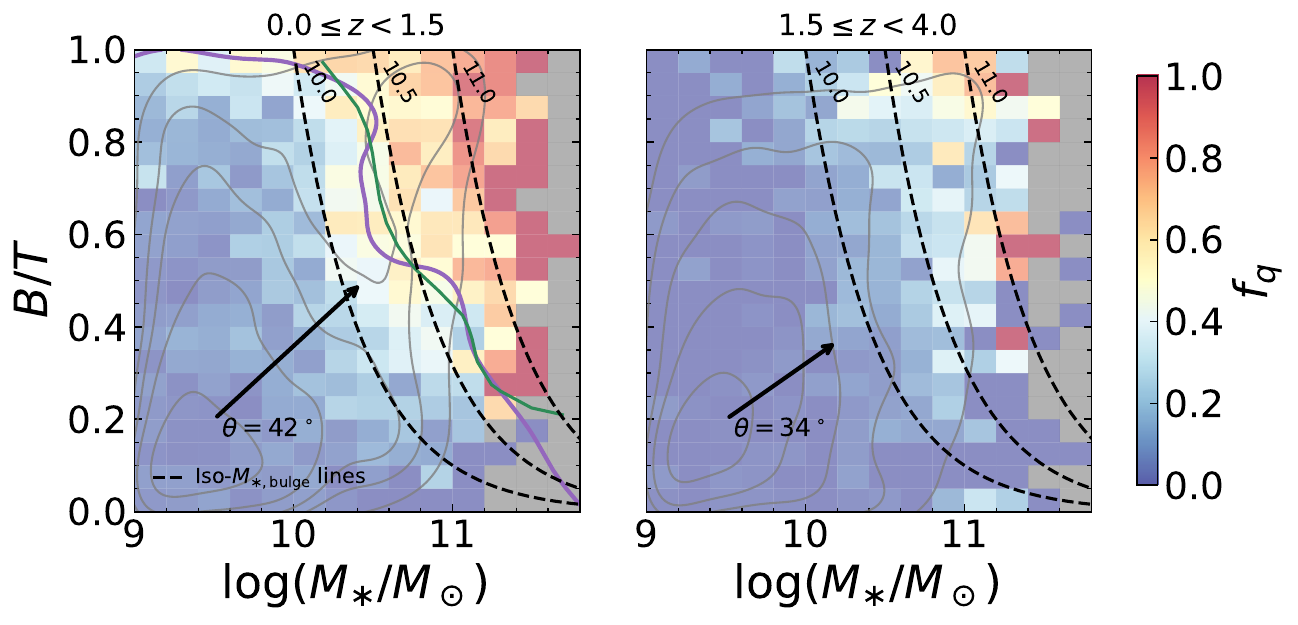}
    \caption{Fraction of quenched galaxies $f_Q$ in the galaxy structure (characterized by $B/T$) versus stellar mass $M_\star$ plane, using the COSMOS2025 stellar mass ($M_\star$) values. Iso-bulge mass lines are displayed in black, and density contours in grey. For the left plot, the transition marked by $f_Q = 0.5$ is shown, using both a logistic Generalized Additive Model (in purple) and a smoothing of the 2D histograms (green). The arrows represent the association between quiescence, $B/T$ and $M_\star$ from their correlations (see text).}
    \label{fig:fraction-quenched-sSFR}
\end{figure*}

In Fig. \ref{fig:fraction-quenched-sSFR}, we show the fraction of quenched galaxies ($f_Q$) in cells of the $B/T - M_\star$ plane to disentangle the effect of mass and morphology in the quenching of galaxies. We adopt here the definition of a quenched galaxy from \citet{pacifici_2016_EvolutionStarFormation}, based on the galaxy sSFR (obtained in the COSMOS2025 catalogue, for the full galaxy, not separating its bulge and disk components\footnote{The limited wavelength coverage of COSMOS-Web imaging only covers rest-frame UV for $z \gtrsim 3$, so we are unable to constrain star-formation and quenching separately for the bulge and disk in most of the galaxies of our sample, as mentioned in Sect. \ref{sec:methodo-SED}}), and discuss in Appendix \ref{app:quenching-def} how similar results are obtained using a quenching definition from NUV-r-J colours (from \citealp[]{ilbert_2013_MassAssemblyQuiescent}). We observe that $f_Q$ increases with both $B/T$ and $M_\star$. We over-plot on this plane lines of iso-$M_{\star, \rm bulge}$ whose shape convincingly delineates the top-right region of high $f_Q$. We do not show equivalent iso-$M_{\star, \rm disk}$ lines but they would appear as symmetric of the iso-$M_{\star, \rm bulge}$ around the $B/T=0.5$ line. In addition, two solid lines represent the threshold $f_Q=0.5$, separating the star-forming and quenched dominated regimes: the green line was obtained  by smoothing the 2D histogram with a Gaussian filter and then extracting the $f_Q=0.5$ contour, the purple line results from a two-dimensional logistic Generalized Additive Model (GAM) fitted to the individual galaxies, with the transition defined by the $P(Q)=0.5$ contour. These two demarcation lines agree with each other, and follow roughly the $\log(M_{\star, \rm bulge}/M_\odot) = 10.5$ line. Finally, we display as arrows the association between quiescence and the two dimensions of the plane. Their horizontal and vertical components are the partial Spearman correlations between quiescence and each variable, controlling for the other. The angle therefore indicates their relative conditional associations, while the length represents their combined correlation strength (between 0 and 1, scaled to the plot length). These arrows therefore represent the overall direction of quenching. We obtained angles and strengths (with 16-84th bootstrap errors from 1000 realizations) of $\theta = {41.6^{\circ}}^{+1.3}_{-1.3}$, $S=0.449^{+0.010}_{-0.010}$ for $0 < z < 1.5$ and $\theta = {34.0^{\circ}}^{+1.9}_{-2.0}$, $S=0.307^{+0.011}_{-0.011}$ for $1.5 < z < 4$, again confirming the joint role of mass and morphology, and a direction of quiescence towards higher bulge masses.

We also note that if the increase in the fraction of quenched galaxies toward high $B/T$ and high $M_\star$ follow similar behaviour for both redshift bins, the increase is much steeper at low redshift and leads to a top-right region fully dominated by quenched galaxies, whereas for higher redshift we move away from only star-forming systems to a more balanced mix of objects, with $f_Q$ of 0.60 at low z against 0.34 at high-z for all galaxies with $\log(M_{\star, \rm bulge}/M_\odot) > 10.5$. 

\subsubsection{Random Forest classifier for quenching prediction} \label{sec:results-quenching-RF-importance}

To further gain insight on the galaxy parameters that control quenching, we use Random Forest (RF) classifications, as this method provides a flexible, non-parametric approach to quantify how different galaxy properties contribute to the separation between star-forming and quenched populations. Feature-importance measures can then be used to assess the relative predictive power of each parameter, identifying which physical properties most strongly influence the classification, but also how their individual contributions compare when multiple correlated galaxy properties are considered simultaneously. We use the python package \texttt{scikit-learn} \citep{pedregosa_2018_ScikitlearnMachineLearning} for this part of the analysis.

A RF is applied to the four mass parameters $M_\star$, $B/T$, $M_{\star, \rm bulge}$ and $M_{\star, \rm disk}$ to determine the star-forming or quenched state of galaxies. To avoid over-fitting (or under-fitting) issues, we vary the minimum sample size per leaf (\texttt{min\_sample\_leaf}) and then the maximum depth allowed for each tree (\texttt{max\_depth}) and tune these parameters by balancing training and validation performance, seeking the simplest model that retains strong predictive performance on unseen data. We end up choosing \texttt{min\_sample\_leaf}=30 and \texttt{max\_depth}=7. We split the training and testing samples so they contain 70\% and 30\% of the sample respectively, and use \texttt{class\_weight = balanced} to take into account the lower number of quenched galaxies compared to star-forming ones. The process is repeated 100 times so bootstrap uncertainties can be obtained for all values. The RF achieves a ROC AUC (area under the Receiver Operating Characteristic curve) of $0.822 \pm 0.007$ and an average precision (AP) of $0.48 \pm 0.02$, hence a fourfold improvement over the 0.12 AP expected for a random classifier as $f_Q=0.12$, demonstrating significant predictive power despite the strong class imbalance.

\begin{figure}
    \centering
    \includegraphics[width=\linewidth]{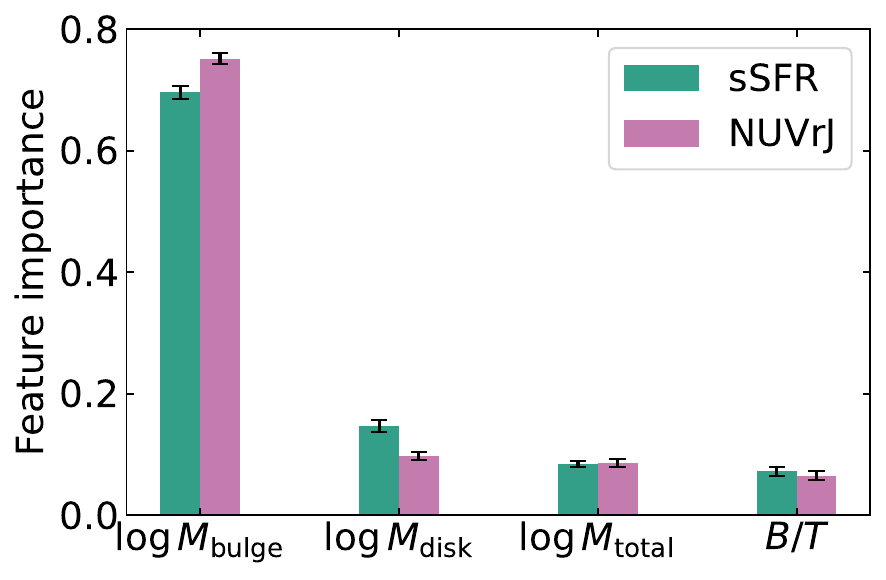}
    \caption{Feature importance values for the four mass parameters used in the Random Forest classification, with the colour of the bars indicating the selection used for quenched galaxies (see Appendix \ref{app:quenching-def}). Both approaches lead to a stable and consistent dominance of the bulge for predicting quenching.}
    \label{fig:RF_feature_importance}
\end{figure}

In a RF classification, feature importance quantifies how much each input variable contributes to the model's predictive performance, i.e. how useful it is for distinguishing between the different classes. The feature importance values are shown in Fig. \ref{fig:RF_feature_importance} and listed in Table \ref{tab:rf_importance}. In Fig. \ref{fig:RF_feature_importance}, we also show the results for another selection of quenched galaxies based on NUV-r-J colors, which is further discussed in Appendix \ref{app:quenching-def} and leads to similar results. This demonstrates that the bulge mass is the most predictive parameter by a significant margin.

\begin{table*}
    \centering
    \caption{Feature importance and classification performance of the Random Forest models. The first two columns report the mean feature importance and permutation importance, with their standard deviations, obtained from the four-feature RF classifier. The final two columns give the mean ROC AUC and average precision (AP), with their standard deviations, obtained from RF classifiers trained using each feature individually.}
    \label{tab:rf_importance}
    \begin{tabular}{lcccc}
        \hline
        Feature &
        Feature importance &
        Permutation importance &
        ROC AUC &
        AP \\
        \hline
        $\log M_{\mathrm{bulge}}$
        & $0.696 \pm 0.011$
        & $0.108 \pm 0.019$
        & $0.777 \pm 0.009$
        & $0.413 \pm 0.018$ \\

        $\log M_{\mathrm{disk}}$
        & $0.147 \pm 0.009$
        & $0.041 \pm 0.005$
        & $0.668 \pm 0.007$
        & $0.208 \pm 0.007$ \\

        $\log M_{\mathrm{total}}$
        & $0.084 \pm 0.005$
        & $0.081 \pm 0.012$
        & $0.766 \pm 0.006$
        & $0.355 \pm 0.011$ \\

        $B/T_{\mathrm{mass}}$
        & $0.072 \pm 0.008$
        & $0.030 \pm 0.008$
        & $0.728 \pm 0.010$
        & $0.304 \pm 0.015$ \\
        \hline
    \end{tabular}
\end{table*}

We also build an RF classifier using subsets of the four mass parameters considered. We notice that using only two (or three) parameters out of four barely degrade the ability of the RF classifier, with ROC AUC all above 0.80, and AP over 0.44, because the four parameters can be reconstructed from two so no information is lost. 

Taking individual parameters separately, the performance logically drops, but with great variation depending on the remaining parameter considered. The ROC AUC are $0.777 \pm 0.009$, $0.766 \pm 0.006$, $0.728 \pm 0.010$ and $0.668 \pm 0.007$ and the AP are $0.41 \pm 0.02$, $0.36 \pm 0.01$, $0.30 \pm 0.02$ and $0.21 \pm 0.01$ for the bulge mass, total mass, B/T and disk mass, respectively. This confirms the superior predictive power of the bulge mass, as seen previously in \cite{bluck_2014_BulgeMassKing, lang_2014_BulgeGrowthQuenching, bluck_2022_QuenchingGalaxiesBulges, brownson_2022_WhatDrivesGalaxy}  -- albeit in different data, at mostly lower redshift. The satisfying performance achieved by the RF only using either the total mass or $B/T$ is due to their strong correlation with bulge mass, whereas the disk mass is the least interesting parameter to infer the quenching state of a galaxy.

\section{Discussion} \label{sec:discussion}

\subsection{The systematic settlement of the Hubble sequence since z=4} \label{sec:discussion-Hubble-seq}

The Hubble sequence describes a series of galaxy morphological types, with decreasing bulge prominence along it. Our results (from Sect. \ref{sec:results-varying-mix-morpho} mainly) show that the Hubble sequence is assembled progressively, both in cosmic time and in stellar mass. At fixed mass, the fraction of LTG declines steadily from $z\sim4$ to $z\sim0$, while the fractions of B+D and ETG systems rise, and at all redshifts the LTG fraction decreases towards higher masses, as shown in Fig. \ref{fig:class_fraction_morphologies_vs_redshift}. 

Therefore, the Hubble sequence builds up first at high masses and later at low masses, in a scenario of morphological downsizing, in agreement with previous studies \citep{mortlock_2013_RedshiftMassDependence}. At low redshift and $M_\star \gtrsim 10^{10.5}\,M_\odot$, bulge-bearing systems (B+D and ETG) dominate, in line with the mass-dependent morphological mix measured in the local Universe \citep{kelvin_2014_GalaxyMassAssembly, moffett_2016_SMF_galaxy_type}. Towards higher redshift, the declining B+D and ETG fractions at fixed mass agree qualitatively with HST-based studies out to $z\sim3$ \citep{mortlock_2013_RedshiftMassDependence, huertas-company_2016_MassAssemblyMorphological, margalef-bentabol_2016_FormationBulgesDiscs}, although a direct comparison of absolute fractions (which differ among works) is made difficult by the different classification schemes used, rest-frame wavelengths probed, and other selection effects (mass completeness limits most importantly). Our use of F444W probes rest-frame wavelengths of $\sim0.9\,\mu$m at $z=4$ and $\gtrsim 2\,\mu$m at $z<1.2$, so it traces the old stellar mass and is much less sensitive to clumpy star-forming regions and dust than rest-frame UV/optical imaging. 

At $z>3$, we find that, across all masses probed ($M_\star > 10^9 M_\odot$) a majority of galaxies are disk-dominated, consistent with the abundant disk-like systems reported with JWST \citep{ferreira_2022_PanicDisksFirst, ferreira_2023_JWSTHubbleSequence, kartaltepe_2023_CEERSKeyPaper, jacobs_2023_EarlyResultsGLASSJWST}. We stress that a low S\'ersic index (our criterion for LTG classification) does not imply a dynamically cold, rotation-supported disk: kinematic surveys show that high-redshift disks are turbulent and settle only gradually \citep{wisnioski_2015_KMOS3DSurveyDesign, ubler_2019_EvolutionOriginIonized}, so morphological and kinematic settling need not coincide. The prominence of B+D systems, which emerge before ETGs dominate at a given mass, suggests that bulges are commonly built within pre-existing disks rather than through the complete destruction of the disk. The higher star-formation rates found in disks compared to bulges also suggest mass transfer from disks to bulges to be reconciled with the mass evolution of both components \citep{margalef-bentabol_2018_StellarPopulationsStellar}.

Local IFU surveys, such as CALIFA and MaNGA have established that bulges are generally older and more metal-rich than their surrounding disks and that stellar populations often exhibit inside-out gradients \citep{gonzalezdelgado_2015_CALIFASurveyHubble, mendez-abreu_2021_OriginBulgesDiscs, johnston_2022_BUDDIMaNGAIIStarformation, jegatheesan_2024_BUDDIMaNGAIIIMassassembly}. However, these relations are difficult to read as direct assembly order evidence: a young disk may be only a layer of recent star formation on an older population, and at old ages, age-metallicity degeneracies and Gyrs of migration, secular evolution and mergers blur the original formation sequence. Our results disfavour the simple picture of bulges forming first and disks assembling around them, that could be derived from these inside-out stellar population gradients. It also stresses the need to perform similar IFU analyses (with NIRSpec/IFU) resolving bulge+disk systems at high redshifts, while these structures are still assembling, and when age diagnostics are at their most sensitive, to effectively turn their stellar populations into a direct record of assembly order.

\subsection{Physical mechanisms for bulge and disk growth} \label{sec:discussion-bulge-disk-growth}

The different sizes, size--mass relations, and different evolution with redshift of these relations, for bulges and disks constitute evidence that different physical processes are responsible for bulge and disk growth. 

Regarding disks, their sizes are thought to be determined by the angular momentum of the halo gas, so that $R_d \propto \lambda R_{\rm vir}$, with $\lambda$ the spin parameter and $R_{\rm vir}$ the halo virial radius \citep{fall_1980_FormationRotationDisc, mo_1998_FormationGalacticDiscs}. As a consequence, the log-normal distribution of halo spin parameters, which is nearly independent of halo mass \citep{Bett_2007_SpinShapeDark} and redshift \citep{rodriguez-puebla_2016_HaloSubhaloDemographics}, implies a roughly constant size scatter of order $0.2$ dex \citep[from $\sigma_{\ln\lambda}\simeq0.5$ in][]{bullock_2001_UniversalAngularMomentum}, in agreement with the constant intrinsic scatter we measured for the disk relation ($\sigma(\log R_d) \in [0.16,0.18]$). It also matches the scatter reported for late-type (hence disk-dominated) galaxies in previous size--mass relation analyses (0.16-0.19 dex in \citealp{vanderwel_2014_3DHST+CANDELSEvolutionGalaxy} for $z<3$, and 0.20 dex in \citealp{shen_2003_SizeDistributionGalaxies} for z=0). 

The constancy of the scatter suggests that disk sizes remain tied to the halo over the whole redshift range, even though the disks at $z>2$ are likely turbulent and clumpy \citep{wisnioski_2015_KMOS3DSurveyDesign}, and that processes that could add scatter, such as mergers and strong feedback, do not dominate the population. Moreover, at fixed mass the virial radius scales approximately as $(1+z)^{-1}$ in the matter-dominated regime, so disks should be more compact at earlier times, as we measure here with $R_0$ scaling as $(1+z)^{-0.69 \pm 0.04}$ \citep[see also][]{kravtsov_2013_SizeVirialRadiusRelation, somerville_2018_RelationshipGalaxyDark, allen_2017_SizeEvolutionStarforming, mowla_2019_COSMOSDASHEvolutionGalaxy}. The progressive increase of $R_0$ is consistent with inside-out growth, in which later-accreted gas carries more angular momentum and builds the outer disk \citep{stewart_2011_OrbitingCircumgalacticGas, pezzulli_2015_InstantaneousRadialGrowth, danovich_2015_FourPhasesAngularmomentum, tacchella_2015_EvidenceMatureBulges, baker_2025_CoreStarformingDisca}.

Regarding bulges, the characteristics of their size--mass relations are much different in almost all aspects. Notably, their relations are flatter at all redshifts, their intrinsic scatter is larger and variable ($\sim0.2$–$0.32$ dex), and the redshift evolution of $R_0$ is weaker than for disks. A weaker link between size and mass is expected if bulge sizes are not regulated by halo properties but by the way in which they formed, especially as different channels of formation contribute to bulge growth. Among the suggested scenarios we can cite: dissipative gas compaction, driven by violent disk instability, counter-rotating streams, or wet mergers, which produces compact central components at high redshift \citep{ceverino_2015_EarlyFormationMassive, zolotov_2015_CompactionQuenchingHighz, tacchella_2016_ConfinementStarformingGalaxies}, migration and coalescence of giant clumps which builds bulges inside existing disks \citep{noguchi_1999_EarlyEvolutionDisk, bournaud_2007_RapidFormationExponential}, dry minor and major mergers, which contribute to bulge growth through different channels: major mergers can redistribute stars into spheroidal structures through violent relaxation, while minor mergers gradually increase bulge masses through stellar accretion and dynamical heating of the host disk \citep{hopkins_2009_HowDisksSurvivea, hopkins_2010_MergersBulgeFormation, mendez-abreu_2014_SecularMergerbuiltBulges, martin_2018_RoleMergersDriving}. Finally, secular evolution processes can form nuclear substructures \citep[bars and disks;][]{mendez-abreu_2014_SecularMergerbuiltBulges, leconte_2026_NuclearDiscCosmic, luo_2026_UbiquitousNuclearDisks}, seen as bulges in imaging. Because the typical sizes produced by these mechanisms differ, a population that mixes them will show a broad size distribution at fixed mass, as observed. The diversity of these formation channels is also supported by the diversity observed in bulges of local galaxies \citep{quilley_2023_TailoringGalaxiesSizeluminositysurface, breda_2023_ExploringGenesisSpiral}, and the composite nature of bulges mixing rotation-supported and dispersion-supported components \citep{mendez-abreu_2014_SecularMergerbuiltBulges, erwin_2015_CompositeBulgesCoexistence}. 

The weaker evolution of $R_0$ for bulges implies that, the ratio of bulge to disk size at fixed mass increases with redshift: at $z\sim4$ the two components have more similar sizes than at $z\sim0$, which is what would be expected if early bulges are central concentrations formed in situ within clumpy disks rather than the dynamically distinct spheroids of the local Universe. We also emphasize that the relatively weak evolution of bulge sizes should not be interpreted as evidence for negligible bulge growth. Rather, it suggests that bulge mass assembly and structural expansion are only loosely coupled. Significant growth in bulge mass can (and does) occur while the characteristic bulge radius evolves comparatively slowly, as explained by the flat size--mass relations found.
As the angular sizes of  bulges are much closer to the PSF FWHM and even below the pixel scale for a share of our galaxies, we caution that the scatter of the relation is surely increased by the difficulty to reliably measure bulges, even if we here discuss the modelled intrinsic scatter taking into account bulge mass and size uncertainties.

Taken together, these results suggest an asymmetry in the way the Hubble sequence is assembled. Disks track the growth of their host haloes and so their sizes evolve smoothly and with limited scatter, whereas bulge sizes reflect a mixture of formation histories whose weight changes with mass and cosmic time. This is consistent with our morphological results, where the growth of the B+D population before the ETG population dominates indicates that bulges are built within existing disks. The flattening of both slopes with redshift may indicate that, at early times, the gas-rich, high-density conditions that favour dissipative bulge formation weaken the dependence of size on mass \citep{dekel_2009_FormationMassiveGalaxiesa}, or alternatively that the high-redshift sample is dominated by systems at a narrower stage of assembly. Distinguishing between these options requires comparison with simulations that follow the two components separately and with kinematic decompositions \citep[e.g.][]{park_2019_NewHorizonOrigin, tacchella_2019_MorphologyStarFormation}. However, we must caution that cosmological simulations still struggle to reproduce some morphological trends and properties of observed galaxies, such as TNG, which produces a loose colour morphology relation \citep[see e.g.][for observational results]{driver_2006_MillenniumGalaxyCatalogue, EC_Quilley_2026_Q1_GalaxyMorphologyCosmicTime}, and does not recover the observed size offset between disks and spheroids at a fixed mass \citep{rodriguez-gomez_2019_OpticalMorphologiesGalaxies}.

\subsection{Bulge growth and galaxy quenching} \label{sec:discussion-bulge-quenching}

The progressive settlement of the Hubble sequence is not solely a matter of structural transformation, but also reflects the evolution of galaxies' star formation activity, to account for the emergence of the local bimodality in galaxy populations, between blue, star-forming spirals and red, quiescent lenticulars and ellipticals. Understanding the establishment of the Hubble sequence therefore also requires examining the processes driving galaxy quenching.

Our results reveal a close connection between the build-up of the bulge and the shutdown of star-formation within galaxies. Indeed, we found in Sect. \ref{sec:results-quenching} and Figure \ref{fig:fraction-quenched-sSFR} that galaxies with a more massive bulge are preferentially quenched, irrespective of whether this bulge mass is achieved through increasing the total stellar mass or through a larger bulge fraction at fixed \(M_\star\). This interpretation is supported by our Random Forest analysis: when total, bulge and disk masses and \(B/T\) are considered simultaneously, bulge mass consistently emerges as the most important predictor of quiescence. 

Importantly, this result is robust to the different definitions of the quiescent population (using either colour or sSFR selection, see Appendix \ref{app:quenching-def}). Our findings therefore extend to \(z\sim4\) and confirm previous analyses that had found bulge mass as the best predictor of quenching \citep{lang_2014_BulgeGrowthQuenching, bluck_2014_BulgeMassKing}, with central velocity dispersion providing an even stronger predictor when kinematic information is available \citep{bluck_2022_QuenchingGalaxiesBulges}. \cite{brownson_2022_WhatDrivesGalaxy} further shows that only the disordered kinematics correlate with quiescence, with rotational velocity having no impact. Taken together, these results suggest that the relevant connection is not simply between morphology and quenching: rather, quiescence appears to be closely linked to the amount of stellar mass assembled in the central pressure-supported component. Moreover, the lower quenched fraction observed at higher redshifts for similar regions of the mass-morphology plane could be interpreted as tentative evidence that bulge growth precedes quenching, as already suggested by \cite{Bluck_2016_ImpactGalacticProperties}, \cite{huertas-company_2025_COSMOSWebEmergenceHubble} or \cite{EC_Quilley_2026_Q1_GalaxyMorphologyCosmicTime}.

Several physical mechanisms could account for this connection. In the Active Galactic Nucleus (AGN) feedback scenario, bulge growth and black-hole growth are naturally coupled because the processes that drive gas towards the galaxy centre can simultaneously build the stellar bulge and feed the central black hole, hence the observed bulge mass - BH mass correlation \citep{kormendy_2013_CoevolutionNotSupermassivea}. The subsequent growth of the black hole can then provide the energy required to heat or expel gas and, in particular, to prevent the replenishment of the cold gas reservoir. In this picture, central stellar-mass build-up would be accompanied by central black hole growth, triggering AGN feedback and therefore quenching the galaxy \citep{croton_2006_ManyLivesActive, piotrowska_2022_QuenchingStarFormation}, such that morphological transformation precedes or accompanies the cessation of star formation \citep{EC_Quilley_2026_Q1_GalaxyMorphologyCosmicTime}. This interpretation is consistent with the results of \citet{bluck_2023_FundamentalSignatureStar}, who argue that quenching is more fundamentally connected to integrated supermassive black hole (SMBH) growth or mass than to instantaneous AGN activity. However, an alternative is that bulge growth and quenching are two consequences of a common compaction event. In simulations and observations, gas-rich inflows can drive galaxies into a compact, high-density phase in which central star formation, bulge growth and black-hole accretion occur simultaneously, followed by central gas depletion and inside-out quenching \citep{tacchella_2015_EvidenceMatureBulges}.

Morphological quenching provides another possible interpretation, whereby the formation of a sufficiently massive spheroid stabilises the remaining gas disk against gravitational collapse \citep{martig_2009_MorphologicalQuenchingStar}, therefore suppressing star-formation without removing the gas reservoir. Simulations show that this dynamical suppression does occur \citep{martig_2013_ATLAS3DProjectXXII, gensior_2020_HeartDarknessInfluence}, and gas-rich early-type galaxies show star formation efficiencies lower than spiral galaxy centres by a factor of $\sim2.5$ \citep{davis_2014_ATLAS3DProjectXXVIII}. At higher redshift, stacked far-infrared data imply substantial gas reservoirs in quiescent galaxies at $z>1.4$ \citep{gobat_2018_UnexpectedlyLargeDust}, and some quenching galaxies at $z\sim1$ retain gas fractions of 13–23\% \citep{belli_2021_DiverseMolecularGas}. However, most massive quiescent galaxies appear gas-poor, both locally \citep{young_2011_ATLAS3DProjectIV, saintonge_2016_MolecularAtomicGas, saintonge_2017_XCOLDGASSComplete} and at higher redshifts ($z\sim0.7$ in \citealp{spilker_2018_MolecularGasContents}, $z\sim1.5$ in \citealp{williams_2021_ALMAMeasuresRapidly}, see also \citealp{whitaker_2021_QuenchingStarFormation}), which indicates that gas has been depleted or expelled rather than merely stabilised. Morphological quenching would naturally lead to the connection between bulge growth and quenching with a sequence in which structural transformation precedes quenching, although the stronger predictive power of bulge mass over \(B/T\), together with the close connection between quenching and central velocity dispersion found in previous work \citep{bluck_2020_AreGalacticStar, brownson_2022_WhatDrivesGalaxy}, may favour a central-potential or AGN-related interpretation over morphology alone. Morphological quenching may therefore operate in some systems, but it is unlikely to be the dominant channel, or the driver at high redshifts (see also \citealp[]{bluck_2026_ReviewGalaxyQuenchingII}).

The observed relation should nevertheless not be interpreted as evidence that bulge growth is universally the cause of quenching. Other mechanisms can produce quiescent galaxies without requiring substantial morphological transformation. In particular, the suppression of fresh gas accretion by a hot circumgalactic medium can quench massive galaxies, while stellar and supernova feedback may be important at lower masses. The existence of both quiescent disks and star-forming spheroids at intermediate and high redshift likewise demonstrates that quenching and morphological transformation are not universally synchronous \citep{brennan_2015_QuenchingMorphologicalTransformation}. Thus, our results are most naturally interpreted as evidence that the build-up of a sufficiently massive central component is a major correlate of quiescence, rather than as proof of a unique causal sequence.

\subsection{Current limitations and perspectives for future work} \label{sec:discussion-limits-perspectives}

\subsubsection{Stellar populations of bulges and disks} \label{sec:discussion_perspectives-stellar-pop}

A limitation of the current study comes from the number of available bands in the analysis. This prevents the computation of rest-frame optical sizes at the lower redshifts due to a lack of bluer band, and overall limits the possibility of separate SED-fitting for the bulges and the disks. While we showed it was enough to derive stellar masses, a wider coverage including notably UV or optical blue (u) bands would be needed to differentiate star-forming and quiescent bulges, as is done in \cite{nedkova_2024_Bulge+discDecompositionHFF} which finds different size--mass relation for bulges depending on their UVJ colours. Similarly, \citet{margalef-bentabol_2018_StellarPopulationsStellar} find that, at $1 < z <3$, 68\% of bulges and 90\% of disks lie in the star-forming region of the UVJ diagram. They also report more dust-obscured star formation in the inner regions of galaxies and higher SFRs in disks than in bulges, which points to mass transfer from disks to bulges to explain the joint evolution of their masses with redshift. As we are interested in bulge growth, the ability to measure star formation within the bulge to assess the importance of in situ growth and secular evolution mechanisms therefore appears critical.

Putting aside the lowest redshifts that have already been well studied by other telescopes, the combination of all JWST broadband filters from F090W to F444W can cover the UV to IR spectrum from $z\sim2$. In that regard the JADES survey, and its morphological catalogue \citep{carreira_2026_JWSTAdvancedDeep} contain precious information to study the star-formation history of bulges and disks and relate them to the picture of bulge and disk growth laid out in this analysis.

In the COSMOS field, for the more resolved examples, the imaging of Euclid VIS instrument, covering the optical range with its $I_E$ band at 0.1'' pixel scale and 0.16'' PSF FWHM is an interesting addition, and the COSMOS field has already been observed by Euclid. The Nancy Grace Roman telescope also promises fruitful improvements in terms of high-resolution wavelength coverage, and deep observations of the COSMOS field are scheduled in the first year of the High-Latitude Wide-Area survey (HLWAS)\footnote{\url{https://roman-docs.stsci.edu/roman-community-defined-surveys/high-latitude-wide-area-survey}}. We also note that the program COSMOS 3D has added observations in the COSMOS field for F200W and F356W, so offers a more exhaustive coverage which is welcome for improving the reliability of SED-fitting, but does not solve the problem of the absence of F090W, which would be a great probe of UV emission below $z \lesssim 3$ to constrain resolved recent star-formation. At a similar wavelength, HST/F814W offers an alternative with still high-resolution, even if poorer than what JWST can achieve.

Overall, a full forward-modelling approach would be the most fruitful avenue for future work. This would involve simultaneously fitting the bulge and disc components with separate stellar population and dust properties, while also modelling the integrated bulge+disc emission, followed by PSF convolution and comparison with the observed data. Such an approach would enable the inclusion of lower-resolution ancillary COSMOS data, providing additional constraints on the SED-fitting.

\subsubsection{The inner structure of bulges} \label{sec:discussion_perspectives-structure-bulges}

Another limitation of this work comes from the difficulty of measuring bulges, especially compact ones, due to their very small apparent size, below the PSF FWHM, even though JWST offers the best-resolution available in any telescope. The removal of sub-pixel scale bulges notably impacts the parameters of the bulge size--mass relation, leading to a flatter slope, less scatter, and an overestimated intercept. The situation will however change with the arrival of the ELT around 2030, whose imager MICADO, in coordination with the adaptive optics system MORFEO, promises to offer a resolution six times better than JWST. MICADO will cover the IYJHK bands, therefore probing at $z \sim 2$ (the peak redshift of the Cosmic Noon) the rest-frame near-UV to the reddest part of the optical with a series of broad, medium and narrow bands, allowing for robust SED-fitting, and analysis of morphological variations across wavelengths, hence probing the different distributions of different stellar populations within a galaxy.

We mentioned in Sect. \ref{sec:data-C25} above the fact that the bulge+disk decomposition uses a de Vaucouleurs profile for the bulge (i.e. $n=4$) and an exponential one ($n=1$) for the disk, as is commonly adopted in the literature, and justified by the continuity with single-S\'ersic profiles displaying $n\sim1$ for disk galaxies and $n\sim4$ for bulge-dominated systems. This choice of a de Vaucouleurs bulge is also motivated by the quality of the data, as a more complex modelling, namely with variable $n_{\rm bulge}$, creates the risk of higher degeneracy, leading to unphysical fits \citep{sazonova_2026_StatmorphlsstQuantifyingCorrecting}. 

On that note, \cite{gadotti_2026_RobustGalaxyImage} argues that $n_{\rm bulge}$ is systematically overestimated in decompositions with limited spatial resolution, which leads to a mismatch in the frequency of nuclear disks ($n_{\rm bulge} \sim 1$) - rather than spheroidal bulges - between the nearby Universe, where they are commonly observed, and higher redshifts. Besides, a ubiquity of nuclear disks and bars at $z\sim3$ was found in simulations \citep[namely in TNG50 in][]{luo_2026_UbiquitousNuclearDisks}. Even though it is reasonable here, this choice means that the information on the bulge profile shape (if measurable) is lost. In the local Universe, \cite{quilley_2023_TailoringGalaxiesSizeluminositysurface} have shown that there was a continuous sequence of bulges (see also \citealp{breda_2023_ExploringGenesisSpiral}) from small, faint bulges with shallow (disk-like, $n \sim 1$) profiles embedded in late-type spirals towards larger and brighter bulges with steeper profiles (typical of spheroidal systems, $n \gtrsim 2.5$) embedded in early spirals and lenticulars. This sequence of bulge properties was therefore matching the (inverse) Hubble sequence of increasing B/T. To better characterize bulge growth and provide constraint on evolutionary mechanisms, the distribution of bulge structural properties would represent valuable information to complement the $B/T$ distribution evolution.

\section{Summary \& Conclusions}

We investigated the evolution of the Hubble sequence from its established redshift at $z \sim 4$ to lower redshift, by analysing the variation in the mix of morphologies, measuring size--mass relations for bulges and disks, and connecting the stellar-mass build-up of bulges to the quenching of star-formation within galaxies.
The main findings of our study are the following:
\begin{itemize}
    \item The Hubble sequence settles progressively. Disk-dominated galaxies prevail at $z > 3$, and at low masses (for all redshifts), and bulge+disk systems and ETGs become more common with time, earlier and faster at higher mass (morphological downsizing). Modelled with $P(B/T | M_\star, z)$, the B/T distribution shifts to higher values with both mass and cosmic time. Bulge+disk systems appear before ETGs dominate at any mass, suggesting that bulges are commonly built within pre-existing disks.
    \item The disk size--mass relations are tight at all redshifts between z=0 and 4, with a constant intrinsic scatter of $0.16-0.18$ dex, consistent with previous observational analyses and slightly below the $\sim 0.2$ values predicted in models where disk growth is regulated by the conservation of the angular momentum of the gas accreted from the halo. Disks grow with cosmic time, with a strong increase of the fiducial scale $R_0$, as the relation also steepens (slope increase).
    \item The size--mass relations for bulges are in comparison rather flat and dominated by scatter. This can be explained by the diversity of bulges formed through different formation mechanisms, such as mergers or secular evolution (e.g. bar-driven growth). Their growth in size with cosmic time is significantly weaker than the one of disks. The flat size--mass relation decorrelates this latter fact from the relative growth in mass observed.
    \item Quenched galaxies are mostly found at high masses and for bulge-dominated galaxies, hence at higher bulge stellar masses. We use Random Forest classifications to confirm that the bulge stellar mass is the best predictor of quiescence in galaxies, through feature importance diagnostics. This result is found for both NUV-r-J and sSFR-based quenched galaxy selection, confirming its robustness. We interpret this connection in a scenario of AGN feedback triggered by episodes of nuclear growth that have built both the bulge and the central SMBH.  
\end{itemize}

Overall, this analysis presents a quantitative analysis of the build-up of the Hubble sequence, which can be seen as a story of bulge growth - in mass - as well as disk extension (and settling). Indeed, taken together, these results point to a Hubble sequence that is assembled progressively and from the inside out, rather than appearing as a fixed set of types. 


The framework introduced with the function $P(B/T | M_\star, z)$ allows us to characterize the mix of morphologies quantitatively. To disentangle between different physical mechanisms transforming the morphology of galaxies (mergers, secular bulge growth, disk fading), it provides a quantitative basis to confront cosmological zoom-in simulations. This formalism will also be further leveraged to include parametrization of the environment and further morphological information (e.g. presence of a bar), so as to provide insight on the mechanisms driving galaxy morphological transformations.

Finally, a more in-depth understanding of the early assembly of bulges and disks would come from their separate star-formation histories, and would demonstrate whether bulge growth is dominated by in situ star formation or by mass transfer from disks. NIRSpec/IFU observations of bulge+disk systems at $z>2$ would show whether the morphological settling seen here is matched by kinematic settling. Higher-resolution imaging (ELT/MICADO) and bulge decompositions with a free S\'ersic index would be needed to test whether the compact bulges seen at high redshift are classical spheroids or nuclear disks and bars. Finally, combining component-level structural measurements with information on environment, kinematics, gas, metallicity and AGN activity, together with comparisons to simulations that follow bulges and disks separately, will be needed to establish the order of events between bulge growth and quenching.

\begin{acknowledgments}
We thank M. Shuntov and L. Yang for advice on using their respective catalogues.  We acknowledge support from the ERC Advanced Investigator Grant EPOCHS (788113), as well as two studentships from the STFC. This work is based on observations made with the NASA/ESA \textit{Hubble Space Telescope} (HST) and NASA/ESA/CSA \textit{James Webb Space Telescope} (JWST) obtained from the \texttt{Mikulski Archive for Space Telescopes} (\texttt{MAST}) at the \textit{Space Telescope Science Institute} (STScI), which is operated by the Association of Universities for Research in Astronomy, Inc., under NASA contract NAS 5-03127 for JWST, and NAS 5–26555 for HST. The authors thank all involved with the construction and operation of JWST, without whom this work would not be possible. 
During the preparation of this work, the author(s) used Copilot, ChatGPT (5.6) and Claude (Sonnet 5.5) to assist with coding the data analysis, drafting the manuscript and language editing. The author(s) reviewed and edited the AI-generated content and take full responsibility for the final manuscript.
\end{acknowledgments}

\facilities{JWST (NIRCam)}

\software{astropy, numpy, matplotlib, linmix, scipy, scikit-learn, CIGALE}

\appendix

\section{Further investigation of the varying mix of morphologies with $M_\star$ and $z$} \label{app:mix-morpho}

The eight-parameter model, including an interaction term between $M_\star$ and $z$ is the following:
\begin{equation}
    \alpha(z,m) =
    \exp\left(a_0+a_1z'+a_2m'+a_3z'm'\right),
\end{equation}
\begin{equation}
    \beta(z,m) =
    \exp\left(b_0+b_1z'+b_2m'+b_3z'm'\right).
\end{equation}
The six-parameter model gives $\log\mathcal{L}=1172.2$,
$\mathrm{AIC}=-2332.3$, and $\mathrm{BIC}=-2287.0$, while the
eight-parameter model gives $\log\mathcal{L}=1178.6$,
$\mathrm{AIC}=-2341.1$, and $\mathrm{BIC}=-2280.8$. Although the additional interaction terms improve the maximum likelihood and AIC, the BIC favours the simpler six-parameter model because of its smaller number of free parameters. This justifies adopting the six-parameter model as our fiducial description of $P(B/T\mid M_\star,z)$. Moreover, the fitted curves observed in Fig. \ref{fig:BT_histograms} show that very similar results are obtained, with only a slight difference for high-mass systems at high redshifts. This is confirmed by the fitted values, which are similar with difference at least several times to an order of magnitude below the 1$\sigma$ uncertainty, and the fact that the interaction terms are comparatively smaller than the independent mass and redshift terms, indicating its lack of impact on the model. These values are the following:
\begin{equation}
\begin{aligned}
a_0 &= 0.122^{+0.009}_{-0.010}, &
a_1 &= 0.098^{+0.012}_{-0.011}, \\
a_2 &= 0.130^{+0.014}_{-0.014}, &
a_3 &= -0.081^{+0.019}_{-0.019}, \\
b_0 &= 0.428^{+0.011}_{-0.011}, &
b_1 &= 0.170^{+0.014}_{-0.013}, \\
b_2 &= -0.315^{+0.016}_{-0.014}, &
b_3 &= -0.061^{+0.019}_{-0.016}.
\end{aligned}
\end{equation}

\section{Impact of the quenching definition: $sSFR$ vs $NUV-r-J$ criteria} \label{app:quenching-def}

Different criterion exist in the literature to differentiate star-forming from quiescent galaxies. In the main text of this paper we use the criterion from \cite{pacifici_2016_EvolutionStarFormation}:
\begin{equation}
    \mathrm{sSFR} < \frac{0.2}{t_{\mathrm{U}}(z)},
    \label{eq:Pacifici2016}
\end{equation}
where $t_{\mathrm{U}}(z)$ is the age of the Universe at redshift $z$. This ensures that current star-formation rate is sufficiently low compared to what is expected from star-forming galaxies of this stellar mass.

But it is also possible to use the rest-frame $NUVrJ$ colours of galaxies, so that quenched galaxies are the ones satisfying:
\begin{equation}
\begin{cases}
    (NUV-r) > 3\,(r-J) + 1,\\
    (NUV-r) > 3.1.
    \label{eq:Ilbert2013}
\end{cases}
\end{equation}
following \citet{ilbert_2013_MassAssemblyQuiescent}. The combination of both colours allow to identify galaxies whose red colours are caused primarily by lack of recent star formation rather than dust attenuation.

\begin{figure}
    \centering
    \includegraphics[width=0.35\linewidth]{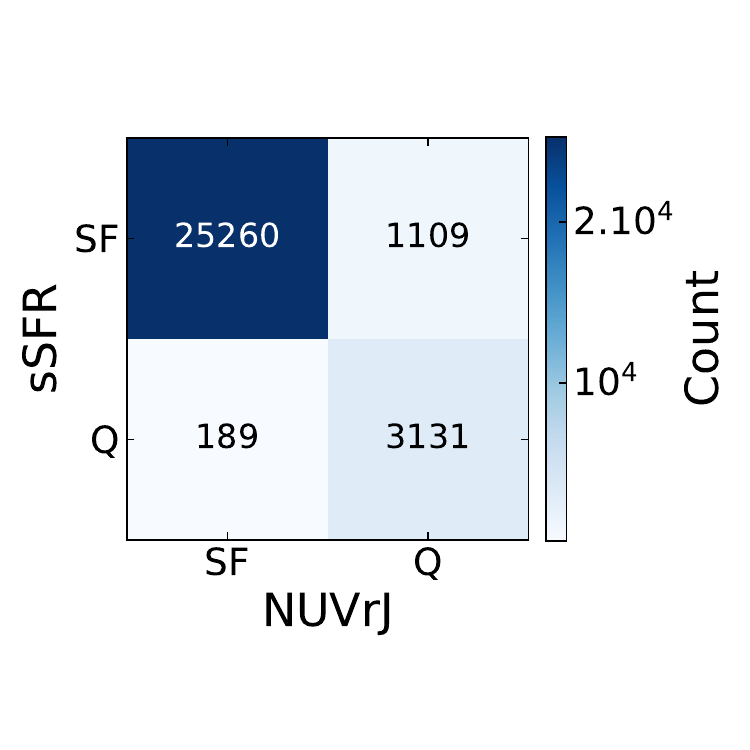}
    \includegraphics[width=0.6\linewidth]{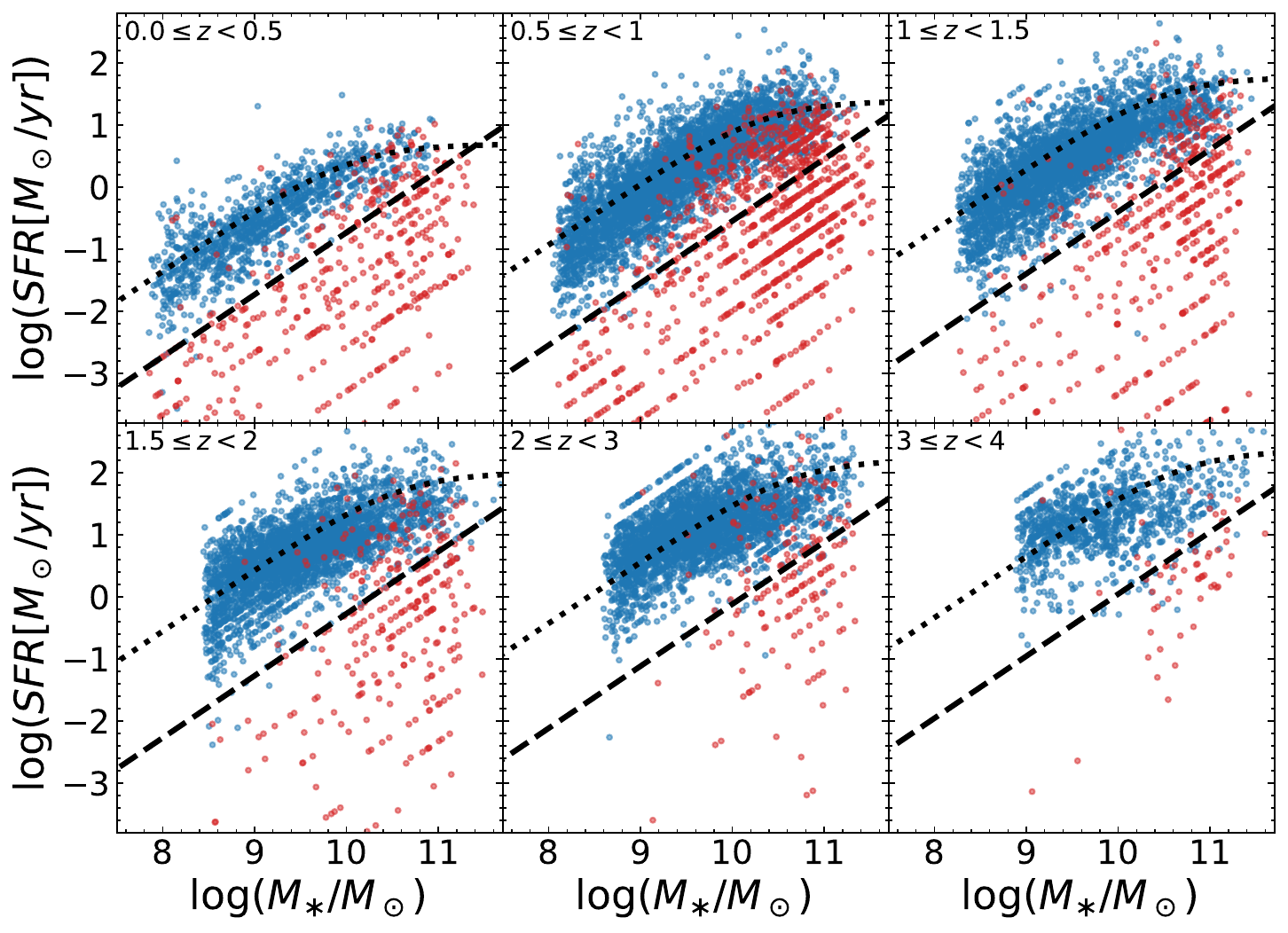}
    \caption{\textit{Left:} Confusion matrix for the classification between star-forming and quenched galaxies between the NUV-r-J and sSFR -based criterion from \cite{ilbert_2013_MassAssemblyQuiescent} and \cite{pacifici_2016_EvolutionStarFormation}, respectively. \textit{Right:} The SFR-$M_\star$ plane with the colour of the points indicating star-forming/quenched galaxies according to their NUV-r-J colours. The star-forming galaxies gather along a diagonal sequence: the main sequence of star-forming galaxies, with the fit from \citep{popesso_2023_MainSequenceStarforming} appearing as a dotted line. The dashed line represents the limit from \cite{pacifici_2016_EvolutionStarFormation} at the redshift center of the bin. While most NUV-r-J quenched galaxies appear below this line, there is significant contamination. We note that galaxies quenched according to their NUV-r-J colours but star-forming in terms of their sSFR still appear in the bottom half of the Main Sequence, softening the disagreement between classifications.}
    \label{fig:quiescent-def-compare}
\end{figure}

We show in Fig. \ref{fig:quiescent-def-compare} that while they overall agree, these two definition lead to different classification. Out of bulge+disk galaxies considered, 95.6\% (28391) have the same classification : 85.1\% (25260) star-forming and 10.5\% (3131) quenched, whereas 3.7\% (1109) and 0.6\% (189) galaxies are star-forming according to their $sSFR$ but quenched based on the $NUVrJ$ criterion, and vice-versa. The colour-colour criterion predicts a larger number of quenched galaxies. We also plot in Fig. \ref{fig:quiescent-def-compare} the SFR-$M_\star$ relation in bins of redshift, showing the dividing line from Eq. \ref{eq:Pacifici2016} in dashed black (quenched below), whereas red and blue points represent quenched and star-forming galaxies following Eq. \ref{eq:Ilbert2013}. We note that galaxies classified as quenched by the latter criterion but not the former still have $SFR$ in the lower half of the star-forming main sequence.

\begin{figure}
    \centering
    \includegraphics[width=\linewidth]{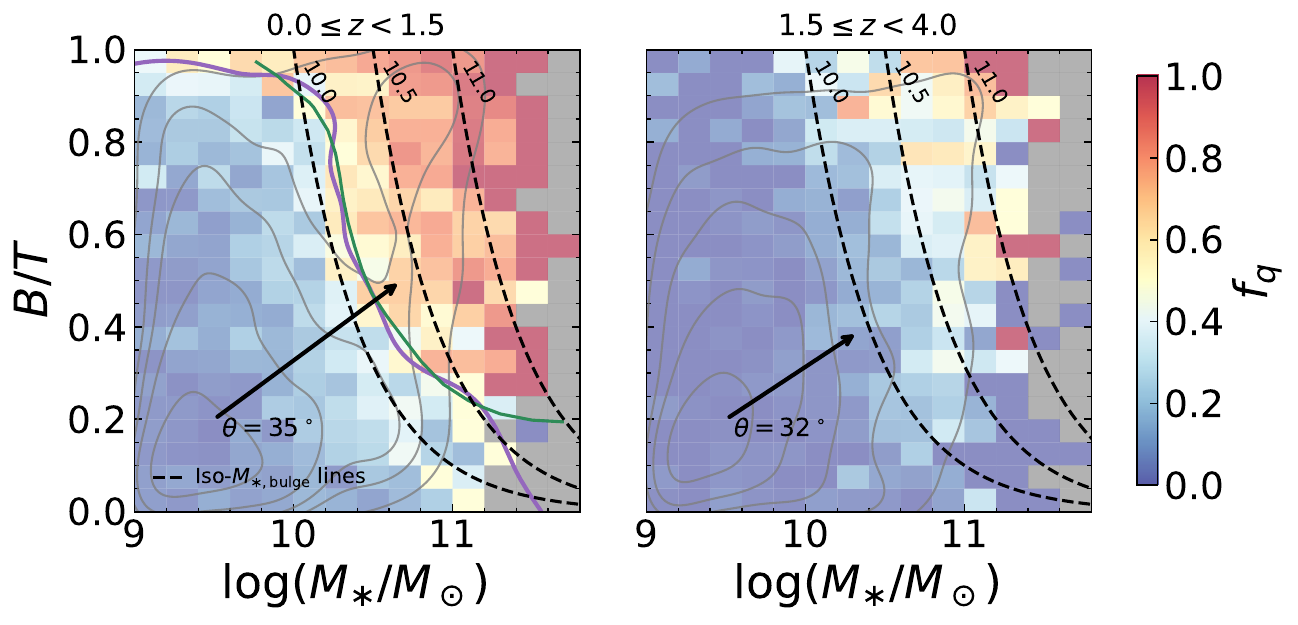}
    \caption{Same as Fig. \ref{fig:fraction-quenched-sSFR} but using the NUV-r-J based criterion instead of the $sSFR$ one to classify galaxies into quenched or star-forming. The same trends that led us to conclude on the joint importance of mass and morphology, and the prominent role of $M_{\star, \rm bulge}$ remain true here, solidifying this conclusion. However, there is an overall higher number of quenched galaxies, which push the transition lines towards lower bulge masses.}
    \label{fig:fraction-quenched-NUVrJ}
\end{figure}

In order to ensure the robustness of the results presented in Sect. \ref{sec:results-quenching}, we reproduced the analysis, using this time the criterion on $NUVrJ$ colours. The results are presented in Fig. \ref{fig:fraction-quenched-NUVrJ} and Table \ref{tab:rf_importance_NUVrJ}. All of the trends highlighted in Sect. \ref{sec:results-quenching} and from which we based the discussion in Sect. \ref{sec:discussion-bulge-quenching} on the importance of the bulge mass in galaxy quenching remain true here. The values obtained for angles and strengths (displayed arrows) in the correlations between $f_Q$, $B/T$ and $M_\star$ are $\theta = {35.5^{\circ}}^{+1.0}_{-1.2}$, $S=0.518^{+0.009}_{-0.009}$ for $0 < z < 1.5$ and $\theta = {32.4^{\circ}}^{+1.7}_{-1.7}$, $S=0.354^{+0.011}_{-0.012}$ for $1.5 < z < 4$, again confirming the joint role of mass and morphology, and a direction of quiescence towards higher bulge masses. A notable difference is that, due to the higher number of quenched galaxies obtained with this method, the bulge mass corresponding to the transition between the star-forming and quenched dominated regions for $0 <z <1.5$ (see left panel of Fig. \ref{fig:fraction-quenched-NUVrJ}) is $\log(M_{\star, \rm bulge} [M_\odot]) \sim 10.1$, hence about 0.5 dex lower than using the $sSFR$-based definition of quiescence.

\begin{table*}
    \centering
    \caption{Same as Table \ref{tab:rf_importance} but using the NUV-r-J based criterion instead of the $sSFR$ one to classify galaxies into quenched or star-forming.}
    \label{tab:rf_importance_NUVrJ}
    \begin{tabular}{lcccc}
        \hline
        Feature &
        Feature importance &
        Permutation importance &
        ROC AUC &
        AP \\
        \hline
        $\log M_{\mathrm{bulge}}$
        & $0.752 \pm 0.009$
        & $0.110 \pm 0.013$
        & $0.799 \pm 0.009$
        & $0.522 \pm 0.017$ \\

        $\log M_{\mathrm{disk}}$
        & $0.097 \pm 0.007$
        & $0.025 \pm 0.003$
        & $0.696 \pm 0.010$
        & $0.299 \pm 0.010$ \\

        $\log M_{\mathrm{total}}$
        & $0.086 \pm 0.006$
        & $0.093 \pm 0.011$
        & $0.792 \pm 0.009$
        & $0.464 \pm 0.016$ \\

        $B/T_{\mathrm{mass}}$
        & $0.065 \pm 0.007$
        & $0.017 \pm 0.003$
        & $0.722 \pm 0.008$
        & $0.377 \pm 0.014$ \\
        \hline
    \end{tabular}
\end{table*}

\section{The bulge mass-disk mass plane}

\begin{figure}
    \centering
    \includegraphics[width=\linewidth]{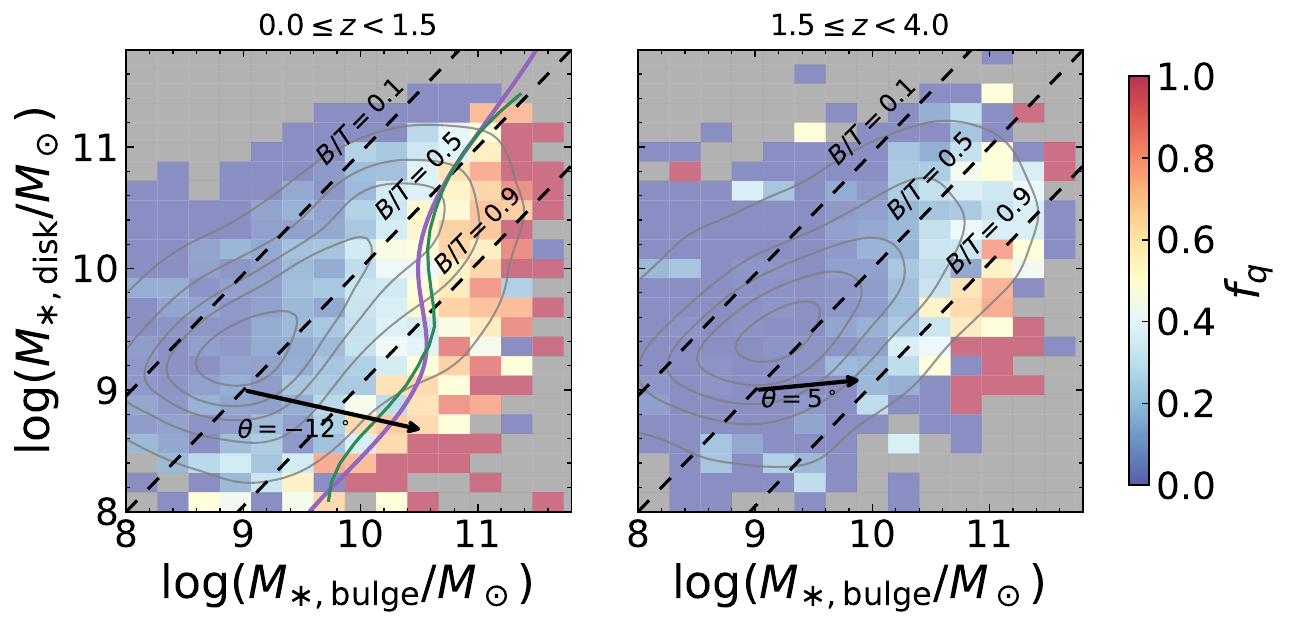}
    \caption{Fraction of quenched galaxies in the $M_{\star, \rm disk} - M_{\star, \rm bulge}$ plane. All other features of the plot are the same as Fig. \ref{fig:fraction-quenched-sSFR}.}
    \label{fig:fraction-quenched-sSFR-mass-disk-bulge}
\end{figure}

\begin{figure}
    \centering
    \includegraphics[width=\linewidth]{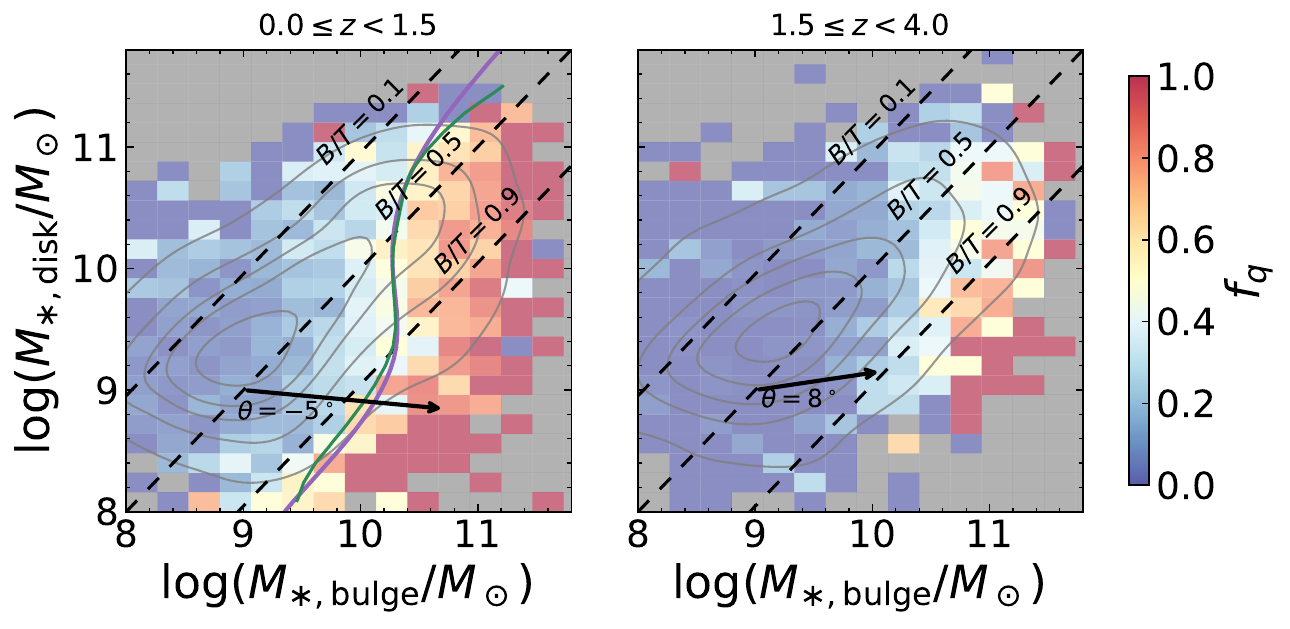}
    \caption{Fraction of quenched galaxies in the $M_{\star, \rm disk} - M_{\star, \rm bulge}$ plane. All other features of the plot are the same as Fig. \ref{fig:fraction-quenched-NUVrJ}.}
    \label{fig:fraction-quenched-NUVrJ-mass-disk-bulge}
\end{figure}

In Sect. \ref{sec:results-quenching-plane}, we investigated the quenching of galaxies in the mass-morphology plane, using $M_{\star}$ and $B/T$. The same information is contained in $M_{\star, \rm disk}$ and $M_{\star, \rm bulge}$ so the investigation can also be made according to these two parameters. Therefore, similarly to Figs. \ref{fig:fraction-quenched-sSFR} and \ref{fig:fraction-quenched-NUVrJ}, we display in Figs. \ref{fig:fraction-quenched-sSFR-mass-disk-bulge} and \ref{fig:fraction-quenched-NUVrJ-mass-disk-bulge} the fraction of galaxies in the $M_{\star, \rm disk} - M_{\star, \rm bulge}$ plane, using the $sSFR$ and $NUV-r-J$ based selections respectively. This offers a different visualisation but leads to the same conclusions on the significance of the bulge mass to predict quenching. The values for the partial correlation arrows are: $\theta = -12.1^{\circ\, +1.5}_{\phantom{\circ}-1.4}$, $S = 0.420^{+0.011}_{-0.010}$ for $0 \leq z < 1.5$, and $\theta = 5.2^{\circ\, +3.2}_{\phantom{\circ}-3.0}$, $S = 0.248^{+0.012}_{-0.011}$ for $1.5 \leq z < 4$, for the $sSFR$ selection and $\theta = -5.1^{\circ\, +1.5}_{\phantom{\circ}-1.3}$, $S = 0.458^{+0.010}_{-0.010}$ for $0 \leq z < 1.5$, and $\theta = 8.1^{\circ\, +2.8}_{\phantom{\circ}-2.6}$, $S = 0.290^{+0.010}_{-0.011}$ for $1.5 \leq z < 4$ for the $NUV-r-J$ selection.

\bibliography{biblio_BD_JWST}
\bibliographystyle{aasjournalv7}

\end{document}